%% file: main.tex
\documentclass[twocolumn]{aastex631}
\usepackage{graphicx}
\usepackage{amsmath}
\usepackage{booktabs}
\usepackage[version=4]{mhchem}
\usepackage{gensymb}
\usepackage[T1]{fontenc}
\usepackage{tablefootnote}
\usepackage{threeparttable}
\let\tablenum\relax
\usepackage{siunitx}

\shorttitle{Twenty New Desert Dwellers}
\shortauthors{Gomez Barrientos et al.}

\begin{document}
\title{How is the Neptune Desert Populated? Insights from 20 Newly Validated Planets}

\correspondingauthor{Jonathan Gomez Barrientos}
\email{jgomezba@caltech.edu}

\input{authors}

\begin{abstract}
    Neptune-sized planets on close-in orbits are notably rare, a distinctive gap known as the ``Neptune desert''. Recent observational and theoretical work suggests that the desert may be populated with stripped cores of Jovian-mass progenitors that underwent either tidal inspiral or high-eccentricity migration, but the significance of this finding is limited by the current small sample size. Here, we statistically validate 20 new transiting planets inside the Neptune desert orbiting FGK stars using light curves from the Transiting Exoplanet Survey Satellite, multi-color ground-based light curves, high-resolution imaging, and stellar spectra. We combine our newly validated sample with the existing population of desert dwellers to explore trends in the host star metallicities, kinematic ages, and rotational velocities relative to the hot Jupiter population and small planets outside the desert. We find that stars hosting desert dwellers exhibit elevated metallicities, span a broad range of ages, and lack a signature of tidal spin-up compared to hot Jupiters. Although tidal inspiral is not ruled out, the combination of these observations favors high-eccentricity migration as the dominant mechanism producing these planets.
\end{abstract}

\section{Introduction}

Transit surveys such as the Kepler Space Telescope \citep{Borucki2010} and the Transiting Exoplanet Survey Satellite \citep[TESS;][]{Ricker2015} have revealed a striking scarcity of Neptune-sized planets on close-in orbits around FGK-type stars, a region of period-radius space known as the Neptune desert \citep[e.g.,][]{Szabo2011, Beauge2013, Mazeh2016, Castro-Gonzalez2024}. This dearth of planets is not an observational bias, but is instead thought to arise from a combination of two distinct physical processes. Models predict that the lower boundary of the desert is sculpted by photoevaporation, which limits the quantity of primordial hydrogen-rich gas that can be retained by sub-Neptune-mass planets \citep{Owen2012}. The upper boundary might be produced by high-eccentricity migration of giant planets \citep{Matsakos2016, Owen2018}. In the high-eccentricity migration model, planets that approach too close to the star during periastron are tidally disrupted. More massive planets are able to withstand stronger tidal forces and thus can have smaller periastra, while less massive planets are tidally disrupted at the same distances. Together, these processes carve out a region of parameter space that is largely, but not entirely, devoid of planets.

We can use the observed properties of the planets in the Neptune desert to constrain their origins. A growing body of radial velocity observations has revealed that these objects are systematically more massive and therefore denser than similarly-sized planets with longer orbital periods \citep[e.g.,][]{Jenkins2020a, Armstrong2020, Osborn2023, Naponiello2023}. The elevated bulk densities of planets in the desert indicate that they must have relatively small hydrogen-helium envelopes. This is difficult to explain with either standard atmospheric escape or planet formation models. Photoevaporation alone is insufficient to strip the envelopes of such high-gravity objects \citep[e.g.,][]{Vissapragada2022}, while cores this massive are expected to accrete substantial envelopes from the proto-planetary disk \citep[e.g.,][]{Pollack1996, Lee2014}. The existence of dense Neptune desert planets therefore requires additional physical processes beyond these standard models. 

Several different hypotheses have been proposed to explain the origin of Neptune desert planets. In the ``top-down'' picture, these objects are the remnant cores of giant planet progenitors that lost their envelopes through one of two dynamical channels: tidal inspiral followed by Roche lobe overflow of hot Jupiters \citep[e.g.,][]{Valsecchi2014, Valsecchi2015, Jackson2016, Hallatt2026} or high-eccentricity migration of cold Jupiters whose envelopes are stripped during close pericenter passages \citep{Faber2005, Guillochon2011, Owen2018, Petrovich2026, Fan2026, Weldon2026, Zanazzi2026}. Alternatively, those objects may have accreted most of their mass late after the dispersal of the proto-planetary disk or opened a gap in the disk \citep{Osborn2023, Armstrong2020}. Other studies have also suggested that these dense planets could have formed in a ``bottom-up'' fashion via collisional mergers of super-Earths and sub-Neptunes \citep{Naponiello2023}. 

Recent observational evidence has begun to favor the top-down picture. \citet{Vissapragada2025} showed that the metallicity distributions of Neptune desert planet hosts and hot Jupiter hosts are statistically indistinguishable, as expected for models that call for Jovian-mass progenitors. In contrast, they showed that stars hosting either small planets or Neptune-sized planets on longer orbits have lower metallicities than those in the desert, disfavoring the same-sized and bottom-up scenarios \citep{Vissapragada2025, Doyle2025, Manni2025}. There are also relatively fewer dense Neptune-sized objects on longer orbital periods \citep[see e.g., the NASA Exoplanet Archive;][]{Akeson2013, Christiansen2025}, where late formation and gap-opening channels should operate with the same efficiency. 

Despite this progress, the sample of known Neptune desert planets around FGK-type stars remains small, with only about $\sim$ 25 known objects prior to this work \citep{Akeson2013, Christiansen2025, Vissapragada2025}. This limits our ability to draw robust conclusions about which formation channel dominates. Fortunately, the TESS mission offers the opportunity to expand this sample, as it has surveyed most of the sky since 2018. In this paper, we systematically examine the full TESS catalog of planet candidates located in the Neptune desert, resulting in the statistical validation of 20 new transiting planets. We then combine these new planets with published systems to characterize the population-level properties of Neptune desert planet hosts. 

This paper is organized as follows. In Section~\ref{sec:candidate_sample} we describe our sample selection, in Section~\ref{sec:observations} we describe our ground-based follow-up observations, and in Section~\ref{sec:pca} we summarize our vetting procedure. We then present our newly validated planet sample in Section~\ref{sec:vetting_results}. In Section~\ref{sec:population_results} we characterize the population-level properties of stars hosting planets in Neptune desert. In Section~\ref{sec:summary} we discuss the implications of our results for the two leading top-down formation hypotheses. Finally, we summarize our results in Section~\ref{sec:conclusions}.

\section{Planet Candidate Sample Selection}
\label{sec:candidate_sample}

TESS has identified nearly 8000 planet candidates to date, a fraction of which fall inside the Neptune desert boundaries. However, not all candidates in the TESS catalog are genuine transiting planets. \citet{Magliano2023a, Magliano2023b} estimated that 75$\%$ of Neptune-sized candidates in the desert are false positives, compared to only 34$\%$ of Neptune-sized candidates on longer orbital periods. To isolate the subset of Neptune desert candidates most likely to be genuine transiting planets, we applied a series of filters and two statistical validation steps.

We began by querying the TESS catalog via the ExoFOP website\footnote{\label{fn:exofop}\url{https://exofop.ipac.caltech.edu/tess/}} in September 2025, retaining only candidates without a definitive TESS Follow-up Observing Program Working Group (TFOPWG) disposition (i.e., excluding ``Known Planet,'' ``Confirmed Planet,'' ``False Positive,'' ``False Alarm,'' and ``Ambiguous Planet Candidate''). We then restricted the sample to candidates hosted by FGK-type stars (4000 K < $T_\mathrm{eff}$ < 6500 K), as the Neptune desert was originally defined for this spectral range, and to candidates whose nominal radii and orbital periods place them within the Neptune desert boundaries as defined by \citet{Castro-Gonzalez2024}.

We downloaded the TESS light curves for the remaining 103 candidates and fit the TESS transits to obtain updated transit parameters and optimal phase-folded light curves (see Section~\ref{sec:lc_model} for details). Based on the updated radii, we then imposed an upper limit of 8~$R_\earth$ on our sample. Although the desert boundaries of \citet{Castro-Gonzalez2024} extend to approximately 10~$R_\earth$ at short orbital periods, candidates with radii larger than 8~$R_\earth$  (approximately the minimum radius of a brown dwarf; \citealt{Sorahana2013}) must be confirmed using mass measurements rather than statistical validation \citep[e.g.,][]{Giacalone2021}. We also imposed a lower limit of 2.5~$R_\earth$, as smaller objects overwhelmingly have masses below 10 $M_{\earth}$ and are most likely drawn from the much larger population of super-Earths and sub-Neptunes near the lower boundary of the desert. This left us with a total sample size of 83 candidates.

Next, we downloaded the contrast sensitivity curves from high-resolution imaging for these 83 candidates from ExoFOP\textsuperscript{\ref{fn:exofop}} where available. In cases where a target had multiple contrast sensitivity curves, we selected the observation that achieved the highest sensitivity, typically corresponding to observations acquired with redder filters and/or larger telescopes. We inspected the high-resolution images to identify any previously unresolved stellar companions. For candidates with bright companions detected (i.e., magnitude difference less than three), we performed a two-component SED fit using the \texttt{species} \citep{Stolker2020} package, a Python toolkit for fitting atmospheric models to spectra and photometry, to derive updated stellar properties for both the target star and its companion. Since these stellar companions were previously unresolved, we fit the combined magnitudes in $V$, Gaia $G$, TESS $T$, 2MASS $JHK$, and WISE $W1$ and $W2$, all of which were accessed from the TESS Input Catalog \citep[TIC;][]{Stassun2019}. Along with these magnitudes, we fit the magnitude differences measured in the high-resolution images. We assumed that the two stars (target and companion) are bound and adopted the target's Gaia DR3 parallax and uncertainty for both components\footnote{While this assumption many not hold for all cases, many companions within 1\arcsec~of Kepler exoplanet hosts are gravitationally bound \citep[e.g.,][]{Horch2014, Hirsch2017}}. We modeled each star with the BT-NextGen atmosphere grid \citep{Allard2012}, fitting for $T_{\rm eff}$, $\log g$, and $R_{\star}$ of each component. We sampled the posterior with \texttt{MultiNEST} \citep{Feroz2009}. 

Using the phase-folded light curves, contrast curves, and updated stellar parameters (where available) as input, we use the \texttt{TRICERATOPS} package (see Section \ref{sec:stat_val} for more details) to compute a preliminary false positive probability (FPP) and a nearby false positive probability (NFPP) for the 83 candidates. Since reducing and fitting ground-based transit light-curves is time-intensive at scale, we used these preliminary FPPs to select the subset of the 83 candidates that were most likely to be validated. We carried forward 34 candidates with preliminary FPP $<$ 0.5 and NFPP $< 10^{-1}$, an expanded definition of the ``likely planet" category (FPP $<$ 0.5 and NFPP $< 10^{-3}$) defined by \citet{Giacalone2021}, for additional vetting. To avoid duplication of effort, we excluded five of these candidates from further analysis, as they had discovery papers in preparation at the time. These targets included TOI-7009 \citep{Morello2026}, TOI-5938 \citep{Morello2026}, TOI-5011 \citep{Lockley2026}, TOI-3862 \citep{Carleo2026}, and TOI-2655 \citep{Daniels2026}. 

For the remaining candidates, we used publicly available light curves from ExoFOP\textsuperscript{\ref{fn:exofop}} to search for wavelength-dependent transit depths, a signature typical of eclipsing binaries. We considered a candidate to have chromatic transit depths if its planet-to-star radius ratios differed by more than $2\sigma$ across filters. We excluded TOI-323, TOI-4331, TOI-5657, TOI-6597, and TOI-7143 from our sample because their ground-based light curves were consistent with either chromatic transit events on-target or off-target transit events. We also excluded targets with preliminary FPPs $>$ 0.015 and NFPPs $> 10^{-3}$ that lacked high precision ground-based light curves (TOI-4286, TOI-4948, TOI-5345, and TOI-5629), as these targets have insufficient data to statistically validate them at this time. On this reduced set of candidates ($N=20$), we independently performed an odd-even test and searched for potential secondary eclipses, finding no significant signals. We note that the TESS Science Office performs similar checks prior to issuing a TOI alert, but typically with fewer sectors of data than were available to us. We then computed the final FPP and NFPP for the remaining 20 candidates (see Section~\ref{sec:stat_val}) using \texttt{TRICERATOPS+}\citep{GomezBarrientos2025}. This resulted in a final sample of 20 statistically validated planets (FPP $<$ 0.015 and NFPP $< 10^{-3}$).

\section{Observations}\label{sec:observations}

In this section, we describe the observations collected for each of the 20 statistically validated planets in our sample. These observations include high-resolution imaging, time-series photometry, and high-resolution spectroscopy, each of which was used to vet and characterize the stellar and planetary properties of our targets. Details of the high-resolution imaging observations and the ground-based photometry are provided in Table~\ref{tab:imaging} and Table~\ref{tab:glcs}, respectively.

\subsection{TESS photometry}\label{sec:tess_dat}
 
In our analysis, we largely used the publicly available Presearch Data Conditioning Simple Aperture Photometry
(PDCSAP; \citealt{Stumpe2012, Smith2012, Stumpe2014}) at a 2-minute cadence from the TESS Science Processing Operations Center (SPOC) pipeline \citep{Jenkins2016}. Four of the targets in our sample — TOI-2688, TOI-6865, TOI-7008, and TOI-7148 — lacked 2-minute cadence SPOC photometry. For these targets, we instead used PDCSAP photometry from the TESS-SPOC pipeline \citep{Caldwell2020}, at 10-minute cadence for TOI-2688, TOI-6865, and TOI-7008, and 200-second cadence for TOI-7148. All photometry was accessed from the Mikulski Archive for Space Telescopes \citep[MAST;][]{MAST} using the \texttt{lightkurve} Python package \citep{2018ascl.soft12013L}.

After downloading the TESS light curves, we further processed the observations to ensure high-quality photometry for our light curve modeling and statistical validation steps. The TESS pipeline light curves can contain residual variability, which affects the quality of transit signals if left uncorrected. To identify such variability in the light curves of the candidates in our sample, we masked the individual transit signals based on the TESS ephemeris and calculated a Lomb-Scargle periodogram \citep{Lomb1976, Scargle1982}. We found that all of our targets exhibited some residual variability, which we modeled and removed using a Gaussian kernel convolution following \citet{Greklek-McKeon2023} to produce flattened TESS light curves. The variable signals that we removed all had relatively low amplitudes without clear periodicities. It is therefore ambiguous as to whether they are residual instrumental systematics or astrophysical in nature.

\begin{table*}[h]
\centering
\caption{Observation details of high-resolution imaging. The contrast sensitivity curves used in our statistical validation analysis are marked in bold.}
\fontsize{8pt}{8pt}\selectfont
\begin{tabular}{lllllll}
\hline
TOI & Telescope & Instrument & Filter & Image Type & Contrast & Date \\ 
 &  &  &  & & (at 1\arcsec) & (UTC) \\ \hline
1701 & & & & & \\ \hline
 & \textbf{Palomar (5 m)} & PHARO & Brgamma & AO & $\Delta 8.5$ & 2022-03-19 \\ \hline
 & Palomar (5 m) & PHARO & Hcont & AO & $\Delta 8.5$ & 2022-03-19 \\ \hline
2405 & & & & & \\ \hline
 & \textbf{SOAR (4.1 m)} & HRCam & I & Speckle & $\Delta 4.4$ & 2020-12-03 \\ \hline
2688 & & & & & \\ \hline
 & \textbf{SOAR (4.1 m)} & HRCam & I & Speckle & $\Delta 4.4$ & 2021-10-01 \\ \hline
3356 & & & & & \\ \hline
 & \textbf{SOAR (4.1 m)} & HRCam & I & Speckle & $\Delta 4.6$ & 2021-07-14 \\ \hline
3694 & & & & & \\ \hline
 & Gemini (8 m) & 'Alopeke & 562 (54) nm & Speckle & $\Delta 4.6$ & 2022-09-14 \\ \hline
 & \textbf{Gemini (8 m)} & 'Alopeke & 832 (40) nm & Speckle & $\Delta 6.9$ & 2022-09-14 \\ \hline
4030 & & & & & \\ \hline
 & \textbf{Palomar (5 m)} & PHARO & Kcont & AO & $\Delta 7.0$ & 2024-07-30 \\ \hline
4128 & & & & & \\ \hline
 & \textbf{SAI-2.5m (2.5 m)} & Speckle Polarimeter & I & Speckle & $\Delta 5.5$ & 2022-02-17 \\ \hline
4408 & & & & & \\ \hline
 & Gemini (8 m) & Zorro & 562 (54) nm & Speckle & $\Delta 5.1$ & 2024-11-12 \\ \hline
 & \textbf{Gemini (8 m)} & Zorro & 832 (40) nm & Speckle & $\Delta 5.9$ & 2024-11-12 \\ \hline
4478 & & & & & \\ \hline
 & \textbf{SAI-2.5m (2.5 m)} & Speckle Polarimeter & I & Speckle & $\Delta 5.4$ & 2021-10-30 \\ \hline
5494 & & & & & \\ \hline
 & \textbf{SAI-2.5m (2.5 m)} & Speckle Polarimeter & I & Speckle & $\Delta 6.1$ & 2023-01-27 \\ \hline
5638 & & & & & \\ \hline
 & Gemini (8 m) & 'Alopeke & 562 (54) nm & Speckle  & $\Delta 5.3$ & 2024-05-27 \\ \hline
 & \textbf{Gemini (8 m)} & 'Alopeke & 832 (40) nm & Speckle & $\Delta 7.8$ & 2024-05-27 \\ \hline
5646 & & & & & \\ \hline
 & \textbf{Palomar (5 m)} & PHARO & Kcont & AO & $\Delta 7.2$ & 2024-01-26 \\ \hline
5872 & & & & & \\ \hline
 & \textbf{SAI-2.5m (2.5 m)} & Speckle Polarimeter & I & Speckle & $\Delta 6.3$ & 2023-08-28 \\ \hline
6349 & & & & & \\ \hline
 & \textbf{SAI-2.5m (2.5 m)} & Speckle Polarimeter & I & Speckle & $\Delta 5.4$ & 2023-09-02 \\ \hline
6823 & & & & & \\ \hline
 & \textbf{SOAR (4.1 m)} & HRCam & I & Speckle & $\Delta 3.9$ & 2024-01-08 \\ \hline
6865 & & & & & \\ \hline
 & WIYN (3.5 m) & NESSI & 562 (44) nm & Speckle & $\Delta 4.8$ & 2024-09-09 \\ \hline
 & \textbf{WIYN (3.5 m)} & NESSI & 832 (40) nm & Speckle & $\Delta 4.8$ & 2024-09-09 \\ \hline
6968 & & & & & \\ \hline
 & \textbf{Palomar (5 m)} & PHARO & Kcont & AO & $\Delta 6.9$ & 2024-08-20 \\ \hline
7008 & & & & & \\ \hline
 & Gemini (8 m) & 'Alopeke & 562 (54) nm & Speckle & $\Delta 4.4$ & 2025-02-17 \\ \hline
 & \textbf{Gemini (8 m)} & 'Alopeke & 832 (40) nm & Speckle & $\Delta 6.2$ & 2025-02-17 \\ \hline
7028 & & & & & \\ \hline
 & WIYN (3.5 m) & NESSI & 562 (44) nm & Speckle & $\Delta 4.6$ & 2024-09-10 \\ \hline
 & \textbf{WIYN (3.5 m)} & NESSI & 832 (40) nm & Speckle & $\Delta 4.5$ & 2024-09-10 \\ \hline
7148 & & & & & \\ \hline
 & \textbf{WIYN (3.5 m)} & NESSI & z & Speckle & $\Delta 5.0$ & 2025-02-19 \\ \hline
 & WIYN (3.5 m) & NESSI & r & Speckle & $\Delta 4.8$ & 2025-02-19 \\ \hline
\end{tabular}
\label{tab:imaging}
\end{table*}

\begin{table*}[h]
\centering
\caption{Observation details of ground-based light curves.}
\fontsize{8pt}{8pt}\selectfont
\begin{tabular}{llllllllll}
\hline
\hline
TOI & Observatory & Date   & Filter(s) & $t_{\exp}$ & $r_\mathrm{phot}$\tablenotemark{\scriptsize a} \\
    &             & (UTC)  &           & (s)        & (\arcsec) \\
\hline

TOI-1701 & LCOGT-McD  & 2020-10-06  & $z_s$  & 45 & 5.85 & & \\
TOI-1701 & LCOGT-McD  & 2020-11-03  & $g', i'$  & 26/18 & 7.78/6.22 & & \\
TOI-1701 & LCOGT-HAL  & 2022-11-24  & $g', r', i', z_s$  & 23/6/7/6 & 3.98/3.98/4.24/3.71 & & \\
TOI-2405 & LCOGT-CTIO & 2020-12-01 & $i'$  & 68 & 6.61 & & \\
TOI-2405 & LCOGT-CTIO & 2021-08-27 & $i'$  & 68 & 5.84 & & \\
TOI-2405 & LCOGT-SAAO & 2023-10-31 & $g', i'$  & 220/68 & 5.45 & & \\
TOI-2688 & TCS & 2025-11-27  & $g', r', i', z_s$  & 15/15/15/15 & 10.88 & & \\
TOI-3694 & TCS & 2024-10-04 & $g', r', i', z_s$  & 25/15/25/25 & 1.74 & & \\
TOI-3694 & LCOGT-HAL & 2024-12-25 & $g', r', i', z_s$ & 93/29/23/39 & 1.59 & & \\
TOI-3694 & LCOGT-McD & 2025-09-10 & $i'$ & 72 & 16.17 & & \\
TOI-4030 & TCS & 2022-05-21 & $g', r', i', z_s$ & 20/25/15/25 & 10.88 & & \\
TOI-4128 & Whitin  & 2023-04-10 & $R$ & 30 & 3.46 & & \\
TOI-4128 & GdP  & 2024-05-09 & $g'$ & 180 & 5.11 & & \\
TOI-4408 & LCOGT-CTOI & 2021-09-14 & $i'$ & 128 & 3.89 & & \\
TOI-4408 & TRAPPIST-South & 2021-10-20 & $I+z$ & 70 & 3.12 & & \\
TOI-4408 & LCOGT-CTOI & 2022-12-04 & $i'$ & 128 & 3.89 & & \\
TOI-4408 & LCOGT-CTOI & 2023-11-16 & $i'$ & 128 & 3.89 & & \\
TOI-4478 & Whitin & 2021-11-05  & $r'$ & 10 & 4.69 & & \\
TOI-4478 & CRCAO & 2021-11-06 & $V$  & 120 & 4.03 & & \\
TOI-4478 & GdP & 2023-06-24 & $g'$  & 60 & 5.84 & & \\
TOI-4478 & CMO & 2023-06-24 & $R$ & 500 & 5.70 & & \\
TOI-5494 & FLWO & 2023-12-08 & $i'$ & 15 & 4.03 & & \\
TOI-5494 & ULMT & 2023-12-10 & $r'$  & 60 & 4.84 & & \\
TOI-5494 & LCOGT-SSO & 2023-12-16 & $g'$  & 93 & 6.57 & & \\
TOI-5638 & TCS & 2023-06-24 & $g', r', i', z_s$ & 20/20/15/20 & 10.88 & & \\
TOI-5646 & TCS  & 2026-03-07 & $g', r', i', z_s$ & 15/15/15/15 & 10.88 &  & \\
TOI-5872 & TCS & 2024-08-24 & $g', r', i', z_s$ & 80/15/80/80 & 10.88 & & \\
TOI-6349 & LCOGT-HAL & 2025-02-21 & $g'$ & 260 & 4.38 & & \\
TOI-6349 & Palomar-Hale & 2025-12-06 & $J$ & 40 & 3.50 & & \\
TOI-6865 & LCOGT-HAL & 2024-09-08 & $g', r', i', z_s$ & 102/35/28/46 & 4.77 & & \\
TOI-6968 & LCOGT-McD & 2024-06-01 & $i'$ & 34 & 4.28 & & \\
TOI-6968 & ULMT & 2024-06-15 & $r'$ & 60 & 4.92 & & \\
TOI-6968 & LCOGT-TEID & 2024-09-08 & $g'$ & 45 & 3.89 & & \\
TOI-6968 & ULMT & 2025-04-28 & $r'$ & 60 & 4.59 & & \\
TOI-7008 & FLWO & 2025-01-11 & $i'$ & 35 & 4.70 & & \\
TOI-7008 & LCOGT-HAL & 2025-02-17 & $g', r', i', z_s$ & 64/29/28/56 & 5.83/5.57/5.57/5.30 & & \\
TOI-7028 & LCOGT-TEID & 2024-07-07 & $i'$ & 84 & 4.28 & & \\
TOI-7028 & LCOGT-TEID & 2024-08-03 & $i'$ & 84 & 3.89 & & \\
TOI-7028 & LCOGT-McD & 2024-09-27 & $g'$ & 130  & 5.06 & \\
TOI-7028 & LCOGT-TEID & 2025-05-31 & $i'$ & 84 & 3.50 & & \\
TOI-7028 & LCOGT-TEID & 2025-09-13 & $i'$ & 84 & 3.50 & & \\
TOI-7148 & LCOGT-CTIO & 2025-04-28 & $i'$ & 40 & 4.28 & & \\
TOI-7148 & ULMT & 2025-05-04 & $r'$  & 40 & 4.76 & & \\
TOI-7148 & LCOGT-SAAO & 2025-05-04 & $g'$  & 70 & 6.22 & & \\
\hline
\end{tabular}
\label{tab:glcs}
\vspace{0.05cm}
\footnotesize
\begin{flushleft}
\textbf{Notes.}
\tablenotemark{a} Radius of the optimal photometric aperture.
\end{flushleft}
\end{table*}

\subsection{Ground-based photometry}

\subsubsection{LCOGT photometry}

We collected multi-band transit observations of several TESS candidates in our sample with the Las Cumbres Observatory Global Telescope network (LCOGT; \citealt{Brown:2013}), which consists of 27 telescopes at seven sites. In this work, we used the 1-meter class telescopes at Teide Observatory, Tenerife (LCOGT-TEID), McDonald Observatory, near Fort Davis, Texas (LCOGT-McD), Siding Spring Observatory, Australia (LCOGT-SSO), Cerro Tololo Inter-American Observatory, Chile (LCOGT-CTIO), and the South African Astronomical Observatory, South Africa (LCOGT-SAAO). We also used the 2-meter class telescope at Haleakala Observatory on the island of Maui, Hawaii (LCOGT-HAL). Each 1-meter telescope has a $4096\times4096$ SINISTRO camera with $0\farcs389$ per pixel resolution, providing a $26\arcmin\times26\arcmin$ field of view. The 2-meter telescope uses the MuSCAT3 multi-band imager \citep{Narita:2020}. We calibrated all LCOGT data using the standard {\tt BANZAI} calibration pipeline \citep{McCully:2018} and performed aperture photometry using {\tt AstroImageJ} \citep{Collins:2017}.

\subsubsection{Palomar photometry}

We observed a partial transit of TOI-6349 on 2025-12-06 UT in $J$ with the Wide-field Infrared Camera (WIRC; \citealt{Wilson2003}) on the 200-inch Hale Telescope at Palomar Observatory, California, USA. Throughout our observations, we used a custom beam-shaping diffuser, which produces a point-spread function (PSF) with a full width at half-maximum of 3\arcsec~\citep{Stefansson2017, Vissapragada2020} to optimize our observing efficiency and photometric precision. We reduced these observations following the same general approach as previous studies \citep{Vissapragada2020, Greklek-McKeon2023, GomezBarrientos2025}, in which the images were dark-subtracted, flat-fielded, background-subtracted, and corrected for dead and hot pixels using calibration frames collected at the beginning of the night. We then extracted photometry from the calibrated images using aperture radii ranging from 5 to 30 pixels in steps of 1 pixel. For each aperture size, we calculated the root mean square (rms) of the target star's light curve and selected the radius that minimized the rms of the light curve (14 pixels; 3.5\arcsec) for all future analysis. 

\subsubsection{TRAPPIST-South photometry}

We obtained a transit of TOI-4408 with the TRAPPIST-South \citep[TRAnsiting Planets and PlanetesImals Small Telescope,][]{Jehin2011,Gillon2011} telescope on 2021-10-20 UT. TRAPPIST-South is a 60-cm robotic telescope located at La Silla Observatory in Chile. It is equipped with a 2K$\times$2K FLI Proline camera with a total field of view of $22\arcmin\times22\arcmin$ thanks to a pixel scale of 0.65\arcsec/pixel. We observed TOI-4408 in a custom \textit{I+z} filter with an exposure time of 70 seconds, totaling 157 measurements. The data reduction and photometric extraction were performed using a custom pipeline built with the \texttt{prose}\footnote{\url{https://github.com/lgrcia/prose}} package \citep{prose_soft,prose_2022}. The reduction step includes the standard bias, dark and flat field corrections, as well as image alignment. We used circular apertures to extract the photometry of the stars in the field, and performed differential photometry. We selected 11 comparison stars and an aperture radius of 3.12\arcsec~to minimize the rms ofthe light curve.

\subsubsection{Whitin photometry}

We observed two targets with the PlaneWave CDK700 (0.7m) telescope at the Wellesley College Whitin Observatory in eastern Massachusetts, USA. We carried out standard data reduction and performed time-series aperture photometry in circular apertures using {\tt AstroImageJ} \citep{Collins:2017}. We observed TOI-4478 on 2021-11-05 UT in $r$ using an FLI CCD camera with $0\farcs67$ pixels and extracted photometry with an aperture of radius $4\farcs7$. We observed TOI-4128 on 2023-04-10 UT in $R$ with an SBIG CCD camera with $1\farcs08$ pixels and used a $6\farcs5$ radius photometric aperture. We used {\tt AstroImageJ}'s capabilities to optimize the set of comparison stars by choosing the combination that resulted in the lowest rms deviation from the preliminary transit model fit. 

\subsubsection{GdP Photometry}

We obtained two full transit observations of TOI-4128 and TOI-4478 on 2024-05-09 UT and 2023-06-24 UT respectively, using a FLI 4710 camera mounted on a RCO 40 cm telescope located at the Grand-Pra Observatory, Switzerland. The FLI4710 had an $11.7' \times 11.7'$ field of view back-illuminated CCD using an E2V CCD47-10 sensor. We took observations in $1\times1$ binned mode, which produced a 0.730\arcsec~ pixel scale. For TOI-4128, we used a Sloan $g'$ band filter with an exposure time of 180 seconds and obtained a total of 108 images over 359 minutes. For TOI-4478, we used a Sloan $g'$ band filter with an exposure time of 60 seconds and obtained a total of 224 images over 284 minutes. We calibrated the images and extracted photometry using {\tt AstroImageJ} \citep{Collins:2017} with apertures of $5.1''$ and $5.8''$ radii. 

\subsubsection{CMO photometry}

We observed a full transit of TOI-4478 on 2023-05-24 UT in $R$ band from the 0.3\,m telescope at Canis Major Observatory (CMO) located near Castelnuovo Magra, Italy. The $1530 \times 1020$ SBIG ST-8XME detector has an image scale of 0.57\arcsec~per pixel, resulting in a $21' \times 14'$ field of view. The images were calibrated and differential photometric data were extracted using {\tt AstroImageJ}. We used a circular photometric aperture with a radius of 5.7\arcsec, which excluded flux from the nearest Gaia DR3 neighbor (Gaia DR3 2185954705163467904).

\subsubsection{ULMT photometry}

We observed full transits of TOI-5494, TOI-6968, and TOI-7148 with the 0.61\,m University of Louisville Manner Telescope (ULMT) at Mt. Lemmon Observatory near Tucson, Arizona, USA on 2023-12-10, 2025-04-28, and 2025-05-02 UT, respectively, in the Sloan $r'$ band. The telescope's $9576\times6388$ ASI 6200 camera provided an image scale of $0\farcs165$ pixel$^{-1}$, resulting in a $26\arcmin\times17\arcmin$ field of view. We calibrated all ULMT data and performed circular aperture photometry using {\tt AstroImageJ} \citep{Collins:2017}.

\subsubsection{CRCAO photometry}

We observed TOI-4478 from the Carlson R. Chambliss Astronomical Observatory (CRCAO) in Kutztown, Pennsylvania, USA on 2021-11-06 UT in the $V$ band, covering a full transit of TOI-4478~b. We used CRCAO's 0.6 m $f/8$ Ritchey--Chr\'etien optical telescope and an SBIG STL-6303E CCD camera. The detector's array of $3072 \times 2048$ 9 $\mu$m pixels provided a $19\farcm5 \times 13\farcm0$ field of view and an effective plate scale of $0\farcs76$ pixel$^{-1}$ with $2 \times 2$ binning. We calibrated all CRCAO data and performed differential aperture photometry using \texttt{AstroImageJ} \citep{Collins:2017}. We adopted an aperture radius of 4.03\arcsec.

\subsubsection{TCS photometry}

We observed full transits of six targets in $g'$,$r'$,$i'$,$z_s$ with the MuSCAT2 \citep{Narita2019} instrument mounted on the 1.52m TCS telescope at the Teide Observatory in the Canary Islands, Spain. MuSCAT2 is capable of simultaneous imaging in four bands, each using a 1k$\times$1k CCD camera with a pixel scale of 0."44 pixel$^{-1}$ and a field of view (FOV) of 7.'4$\times$7.'4. We used the MuSCAT2 pipeline\footnote{\url{https://github.com/hpparvi/MuSCAT2_transit_pipeline}}, described in \citet{Parviainen2020}, to perform the calibration and aperture photometry over a set of comparison stars and aperture radii. 

\subsubsection{FLWO photometry}

On 2025-01-11 UT and 2023-12-08 UT, we observed a transit of TOI-7008.01 and a transit of TOI-5494.01, respectively, in $i'$ band using KeplerCam on the 1.2\,m telescope at the Fred Lawrence Whipple Observatory (FLWO), Mt.\ Hopkins, Arizona. The instrument's Fairchild CCD 486 detector ($4096\times4096$ pixels) has an image scale of $0\farcs672$ per $2\times2$ binned pixel, yielding a $23\farcm1\times23\farcm1$ field of view. Photometric data were reduced and extracted with {\tt AstroImageJ} \citep{Collins:2017}, using an optimized aperture radius of 4.03\arcsec for TOI-3694 and 4.70\arcsec for TOI-7008.

\subsection{High Angular Resolution Imaging}

\subsubsection{Gemini/`Alopeke and Gemini/Zorro}

We observed five of our targets (TOI-3694, TOI-4408, TOI-5638, and TOI-7008) with the `Alopeke and Zorro speckle instruments mounted on the Gemini North and South 8-m telescopes, respectively \citep{Scott2021, Howell2022}. Both instruments provided simultaneous speckle imaging in two bands (562\,nm and 832\,nm), with output data products including a reconstructed image containing robust contrast limits on companion detections \citep{Howell2011, Horch2011}. Depending on the host star magnitude, we obtained seven or eight sets of $1000 \times 0.06$\,s images and processed them using our standard reduction pipeline \citep{Howell2011}. Figure~\ref{fig:cc_grid} shows the final 832\,nm contrast curves and the 832\,nm reconstructed speckle image for each target. We detected no companions brighter than 4--8 magnitudes below the target star from the 8-m telescope diffraction limit (20\,mas) out to 1.2\arcsec, indicating that all five TOIs are consistent with being single stars. At the distances of these TOIs ($d = 188$--$315$\,pc), these angular limits correspond to projected spatial separations of ${\sim}4$--$350$\,AU.

\subsubsection{Palomar/PHARO}

We observed TOI-1701, TOI-4030, TOI-5646, and TOI-6968 on 2022-03-19 UT, 2024-07-30, 2024-01-26 UT, and 2024-08-20 UT, respectively, with the PHARO instrument \citep{hayward2001} on the Palomar Hale 5-m telescope behind the P3K natural guide star AO system \citep{dekany2013}. We collected the data in a 9-point dither pattern in the $H$-continuum, Brackett-$\gamma$, and $K$-continuum filters. We combined the reduced science frames into a single mosaiced image with final resolutions of $\sim 0.1$\arcsec for PHARO.
	
We determined the sensitivity of the final combined AO images by injecting simulated sources azimuthally around the primary target every $20^\circ$ at separations of integer multiples of the central source's FWHM \citep{furlan2017}. We scaled the brightness of each injected source until standard aperture photometry detected it with $5\sigma$ significance. We determined the final $5\sigma$ limit at each separation from the average of all of the determined limits at that separation, and we set the uncertainty on the limit by the rms dispersion of the azimuthal slices at a given radial distance.We detected no stellar companions in any of our AO images, with the exception of TOI-1701, for which we identified a companion at a separation of $2.25 \pm 0.2\arcsec$ (see Figure~\ref{fig:cc_grid}). The companion is $6.82 \pm 0.05$ and $6.66 \pm 0.06$ magnitudes fainter than TOI-1701 in $H$-continuum and Brackett-$\gamma$, respectively.

\subsubsection{SOAR/HRCam}

We obtained speckle imaging observations of TOI-2405, TOI-2688, TOI-3356, and TOI-6823 with the 4.1-m Southern Astrophysical Research (SOAR) telescope \citep{Tokovinin2018}, observing in Cousins $I$. Further details on the SOAR TESS survey observing strategy are given in \citet{Ziegler2020, Ziegler2021}. Figure~\ref{fig:cc_grid} shows the 5$\sigma$ detection sensitivity curves and speckle auto-correlation functions for each target. No stellar companions were detected within 3\arcsec~ of any target.

\subsubsection{SAI}

We observed TOI-4128, TOI-4478, TOI-5494, TOI-5872, and TOI-6349 on 2022-02-17 UT, 2021-10-30 UT, 2023-01-27, 2023-08-28 UT, and 2023-09-02 UT, respectively, with the speckle polarimeter on the 2.5-m telescope at the Caucasian Observatory of Sternberg Astronomical Institute (SAI) of Lomonosov Moscow State University. For the first two targets we used an electron-multiplying CCD (Andor iXon 897) as the detector; for the remaining three we used the upgraded version of the instrument equipped with a CMOS detector \citep[Hamamatsu ORCA-quest;][]{Strakhov2023}. We employed the atmospheric dispersion compensator, which allowed us to observe in the $I_\mathrm{c}$ band. The observations achieved an angular resolution of 0.083\arcsec. We detected no stellar companions around any of the five targets (see Figure~\ref{fig:cc_grid}).

\begin{figure*}
    \centering
    \includegraphics[width=0.95\linewidth]{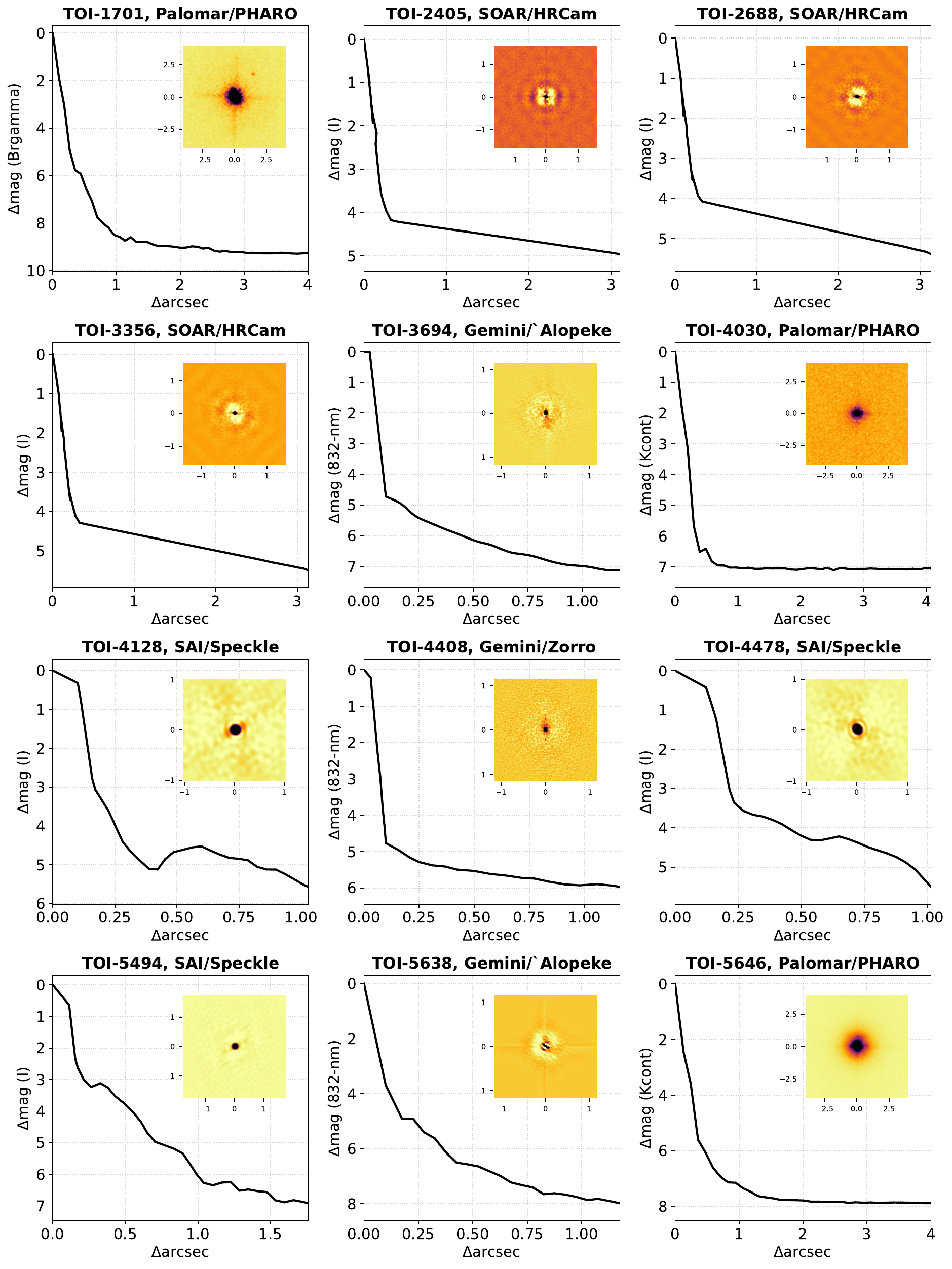}
    \caption{High-resolution images and their corresponding contrast sensitivity curves (black lines). There are no stellar companions detected around any of our targets except for TOI-1701. The companion is located $2.25\arcsec~$ away from the target star and is 6.7 magnitudes fainter in Brackett-$\gamma$.}
    \label{fig:cc_grid}
\end{figure*}

\begin{figure*}
	\figurenum{1}
    \centering
    \includegraphics[width=0.95\linewidth]{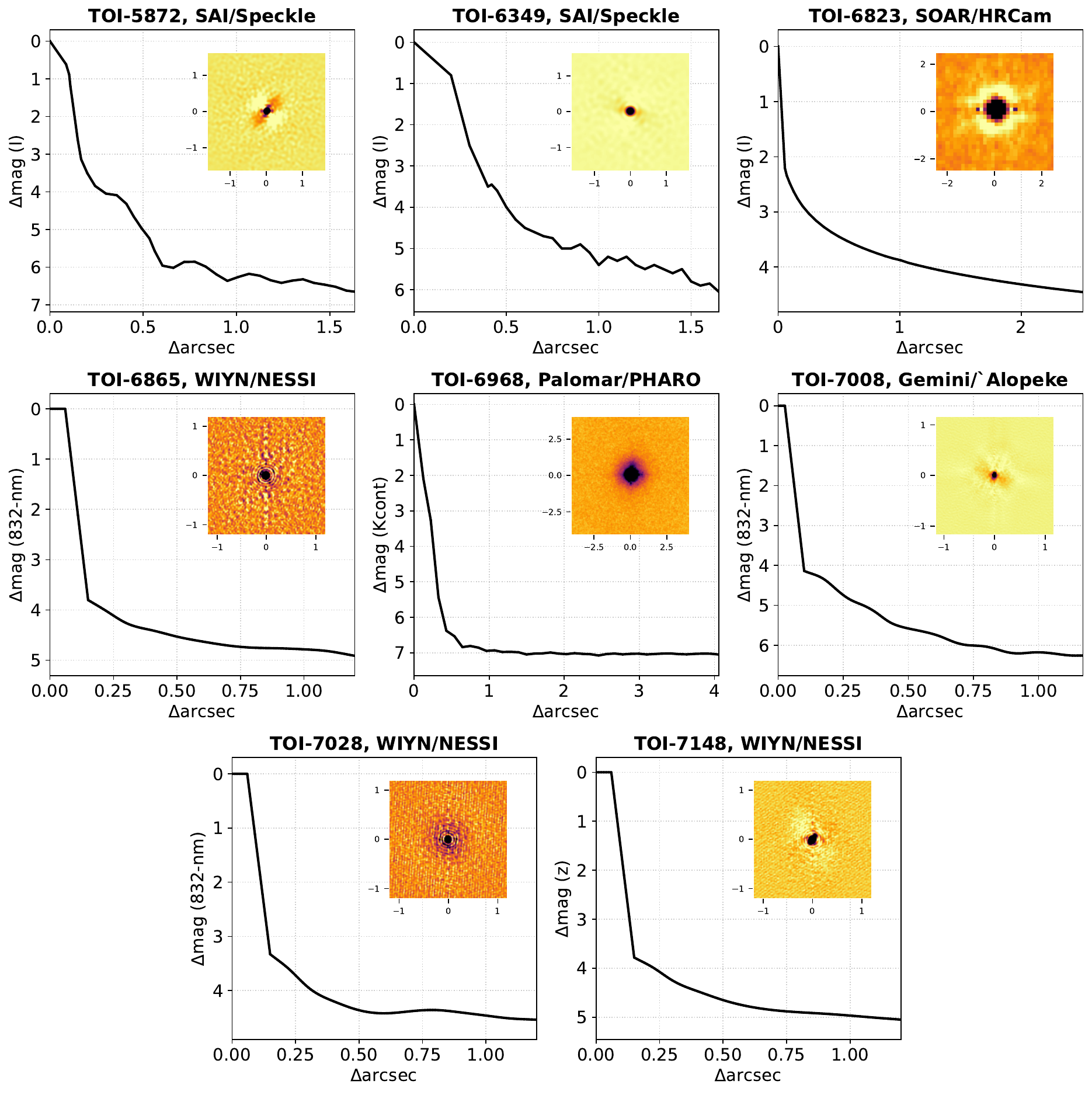}
    \caption{(Continued)}
\end{figure*}

\subsubsection{WIYN/NESSI}

We observed TOI-6865 on 2024-09-09 UT, TOI-7028 on 2024-09-10 UT, and TOI-7148 on 2025-02-19 UT using the NN-EXPLORE Exoplanet Stellar Speckle Imager \citep[NESSI;][]{Scott2018} at the WIYN 3.5~m telescope at Kitt Peak National Observatory. For all three targets, the data consist of 9000 40~ms frames observed simultaneously in two filters.  In the case of TOI-6865 and TOI-7028, we used filters with central wavelengths and widths of $562/44$~nm and $832/40$~nm while for TOI-7148 we used the SDSS $r$ and $z$ filters. NESSI's field-of-view was confined to a $256\times256$ pixel sub-array readout ($4.6\arcsec\times4.6\arcsec$). However, our speckle measurements were further restricted to an outer radius of $1.2\arcsec~$ from the target star during data reduction. A similar set of 1000 speckle frames was taken of a nearby, single star in order to calibrate the PSF of the science target data.

These speckle data were reduced using the pipeline described by \citet{Howell2011}. Among the pipeline products is a reconstructed image of the field surrounding the target in each filter.  We obtained a contrast curve from the reconstructed images by measuring fluctuations in the noise-like background level as a function of separation from the target star. These contrast curves establish the upper limits on the relative brightness of any undetected point source in close proximity to the target. No companion sources were detected in the NESSI data for either TOI-6865, TOI-7028, or TOI-7148 (see Figure~\ref{fig:cc_grid}).

\subsection{High Resolution Spectroscopy}

\subsubsection{TRES spectra}

We obtained high resolution spectroscopy of several target stars using the Tillinghast Reflector Echelle Spectrograph \citep[TRES;][]{tres}, a fiber-fed echelle spectrograph with a wavelength range of $390$--$910$~nm and resolving power of $R = 44000$, mounted on the 1.5m telescope at Fred Lawrence Whipple Observatory (FLWO) in Arizona, USA. We extracted spectra following the procedures outlined in \citet{buchhave2010} and derived stellar parameters using the Stellar Parameter Classification tool \citep[SPC;][]{buchhave2012}. SPC cross-correlates each observed spectrum against a grid of synthetic spectra computed from Kurucz atmospheric models \citep{kurucz1992} to determine the effective temperature ($T_{\rm eff}$), surface gravity ($\log g$), metallicity ($Z$), and projected rotational velocity ($v\sin i$). We report the derived stellar parameters in Table~\ref{tab:stellar_params}. For targets with multiple spectroscopic observations, we report the mean across all epochs as their nominal values. The associated uncertainties reflect adopted noise floors of $50$~K in $T_{\rm eff}$, $0.1$~dex in $\log g$, $0.08$~dex in $Z$, and 
$0.5$~km~s$^{-1}$ in $v\sin i$, following \citet{buchhave2012}.

\subsubsection{HIRES spectra}

We observed TOI-4030 with the High Resolution Echelle Spectrometer \citep[HIRES;][]{Vogt1994} on the 10-m Keck I Telescope as part of the TESS Keck Stellar Spectroscopy (TKS$^2$) Survey (McIntyre et al. in prep, Polanski et al. in prep). We acquired a single out-of-transit, iodine-free spectrum on 2022-08-08 UT, adopting an exposure time of 657 seconds. To derive stellar parameters ($T_{\rm eff}$, $\log g$, [Fe/H], and $v\sin i$), we applied the \texttt{SpecMatch-Syn} \citep{Petigura15} tool, which compares an observed spectrum to synthetic spectra from the library of \citet{Coelho2005}. The results from \texttt{SpecMatch-Syn} are reported in Table \ref{tab:stellar_params}.

\subsubsection{NEID spectra}

We observed TOI-4478 with the NN-EXPLORE Exoplanet Investigations with Doppler spectroscopy (NEID) instrument, a high-resolution ($R \sim 110000$) spectrograph mounted on the WIYN 3.5-m telescope \citep{Halverson2016, Schwab2016, Stefansson2016, Robertson2019}. We obtained a 1200~s exposure with the HR fiber as part of program 2025B-611459. The exposure was taken on 2025-10-29, more than a month before NEID experienced a destabilizing thermal event towards the end of the 2025B semester. Data were processed using the standard NEID data reduction pipeline v1.5.2, and the resulting high-resolution spectrum had a signal-to-noise ratio of 10.4 per-pixel at 550~nm. We obtained spectroscopic parameters by using NEIDSpecMatch \citep{Han2025}, which calculates stellar parameters ($T_{\rm eff}$, $\log g$, [Fe/H], and $v\sin i$) by comparing an observed spectrum with a library of well-characterized spectra. The results from NEIDSpecMatch are reported in Table \ref{tab:stellar_params}.

\begin{table*}
\centering
\caption{A summary of the properties of the host stars in our sample.}
\label{tab:stellar_params}
\begin{tabular}{lllrlllllll}
\hline\hline
TOI & TIC ID & RA & Dec & $V$ & $T_{\rm eff}$ & $R_{\star}$ & $M_{\star}$ & $\log g$ & $Z$ & $v\sin i$ \\
--- & --- & deg & deg & mag & K & $R_{\odot}$ & $M_{\odot}$ & dex & dex & km s$^{-1}$ \\
\hline
1701$^a$ & 274215536 & 99.90 & 42.13 & 11.7 & 4967 $\pm$ 50 & 0.80 $\pm$ 0.04$^e$ & 0.87 $\pm$ 0.05$^e$ & 4.64 $\pm$ 0.10 & 0.28 $\pm$ 0.08 & 2.2 $\pm$ 0.5 \\
2405 & 231297123 & 45.14 & -51.79 & 13.9 & 4001 $\pm$ 122 & 0.76 $\pm$ 0.08 & 0.62 $\pm$ 0.08 & 4.47 $\pm$ 0.12 & \ldots & \ldots \\
2688$^a$ & 98728690 & 44.17 & -15.06 & 12.1 & 5677 $\pm$ 50 & 1.41 $\pm$ 0.07$^e$ & 1.20 $\pm$ 0.07$^e$ & 4.20 $\pm$ 0.10 & 0.47 $\pm$ 0.08 & 3.7 $\pm$ 0.5 \\
3356$^c$ & 229138584 & 25.72 & -48.79 & 12.8 & 5691 $\pm$ 78 & 1.34 $\pm$ 0.06$^e$ & 1.15 $\pm$ 0.08$^e$ & 3.94 $\pm$ 0.14 & 0.42 $\pm$ 0.12 & \ldots \\
3694$^a$  & 470822809 & 23.43 & 59.43 & 13.8 & 4466 $\pm$ 50 & 0.69 $\pm$ 0.03$^e$ & 0.71 $\pm$ 0.04$^e$ & 4.66 $\pm$ 0.10 & 0.10 $\pm$ 0.08 & 3.3 $\pm$ 0.5 \\
4030$^b$ & 390021939 & 277.62 & 56.77 & 13.9 & 5565 $\pm$ 100 & 1.00 $\pm$ 0.05$^e$ & 0.94 $\pm$ 0.06$^e$ & 4.40 $\pm$ 0.10 & 0.16 $\pm$ 0.06 & $<$2.0 \\
4128$^a$ & 137420801 & 128.26 & 82.02 & 12.9 & 5337 $\pm$ 50 & 0.90 $\pm$ 0.04$^e$ & 0.90 $\pm$ 0.05$^e$ & 4.48 $\pm$ 0.10 & 0.11 $\pm$ 0.08 & 4.3 $\pm$ 0.5 \\
4408 & 260189643 & 93.18 & -57.31 & 14.4 & 4389 $\pm$ 122 & 0.66 $\pm$ 0.05 & 0.69 $\pm$ 0.10 & 4.64 $\pm$ 0.09 & \ldots & \ldots \\
4478$^d$ & 233823679 & 303.55 & 54.69 & 12.0 & 5443 $\pm$ 110 & 1.16 $\pm$ 0.05$^e$ & 0.98 $\pm$ 0.06$^e$ & 4.36 $\pm$ 0.09 & 0.24 $\pm$ 0.09 & $<$2.8  \\
5494$^a$ & 14440334 & 110.66 & 16.87 & 12.4 & 5448 $\pm$ 50 & 0.94 $\pm$ 0.04$^e$ & 1.00 $\pm$ 0.06$^e$ & 4.50 $\pm$ 0.10 & 0.32 $\pm$ 0.08 & 2.9 $\pm$ 0.5 \\
5638$^a$ & 154258295 & 210.19 & 53.12 & 11.9 & 5760 $\pm$ 50 & 1.10 $\pm$ 0.05$^e$ & 1.12 $\pm$ 0.06$^e$ & 4.42 $\pm$ 0.10 & 0.38 $\pm$ 0.08 & 3.7 $\pm$ 0.5 \\
5646$^a$ & 366804698 & 198.45 & 5.70 & 11.4 & 6087 $\pm$ 50 & 1.83 $\pm$ 0.08$^e$ & 1.41 $\pm$ 0.08$^e$ & 4.22 $\pm$ 0.10 & 0.36 $\pm$ 0.08 & 4.8 $\pm$ 0.5 \\
5872$^a$ & 138671052 & 320.13 & 46.82 & 12.8 & 5805 $\pm$ 50 & 1.18 $\pm$ 0.05$^e$ & 1.13 $\pm$ 0.07$^e$ & 4.41 $\pm$ 0.10 & 0.17 $\pm$ 0.08 & 5.4 $\pm$ 0.5 \\
6349$^c$ & 470450936 & 66.20 & 53.13 & 13.1 & 6004 $\pm$ 132 & 1.09 $\pm$ 0.05$^e$ & 1.14 $\pm$ 0.07$^e$ & 4.02 $\pm$ 0.23 & 0.34 $\pm$ 0.16 & \ldots \\
6823 & 259884973 & 40.76 & -70.51 & 13.0 & 5517 $\pm$ 129 & 1.19 $\pm$ 0.06 & 0.97 $\pm$ 0.13 & 4.27 $\pm$ 0.08 & \ldots & \ldots \\
6865 & 405269313 & 0.94 & 11.33 & 13.9 & 4185 $\pm$ 114 & 0.88 $\pm$ 0.08 & 0.66 $\pm$ 0.08 & 4.37 $\pm$ 0.10 & \ldots & \ldots \\
6968$^a$ & 121990418 & 289.33 & 38.35 & 12.6 & 5969 $\pm$ 50 & 1.18 $\pm$ 0.05$^e$ & 1.22 $\pm$ 0.07$^e$ & 4.38 $\pm$ 0.10 & 0.36 $\pm$ 0.08 & 5.1 $\pm$ 0.5 \\
7008 & 335661164 & 216.99 & 79.45 & 13.6 & 5170 $\pm$ 125 & 0.95 $\pm$ 0.06 & 0.88 $\pm$ 0.10 & 4.42 $\pm$ 0.08 & \ldots & \ldots \\
7028 & 416195843 & 287.16 & 57.38 & 13.6 & 5340 $\pm$ 129 & 0.92 $\pm$ 0.05 & 0.92 $\pm$ 0.12 & 4.48 $\pm$ 0.08 & \ldots & \ldots\\
7148$^a$ & 351599985 & 254.15 & 22.57 & 12.9 & 5227 $\pm$ 50 & 0.84 $\pm$ 0.04$^e$ & 0.92 $\pm$ 0.05$^e$ & 4.68 $\pm$ 0.10 & 0.26 $\pm$ 0.08 & 1.0 $\pm$ 0.5 \\
\hline
\end{tabular}
\label{tab:stellar_params}
\vspace{0.1cm}
\footnotesize
\begin{flushleft}
\textbf{Notes.}
\tablenotemark{a} $T_{\rm eff}$, $\log g$, $Z$, and $v\sin i$ originate from TRES spectra. Metallicity ($Z$) is reported as the stellar mean metallicity [M/H]. \\
\tablenotemark{b} $T_{\rm eff}$, $\log g$, $Z$, and $v\sin i$ originate from HIRES spectra. Metallicity ($Z$) is reported as the iron abundance [Fe/H]. \\
\tablenotemark{c} $T_{\rm eff}$, $\log g$, and $Z$ originate from \texttt{GSP-Spec} Gaia DR3 \citep{GaiaCollaboration2023}. Metallicity ($Z$) is reported as the stellar mean metallicity [M/H]. 
\tablenotemark{d} $T_{\rm eff}$, $\log g$, $Z$, and $v\sin i$ originate from NEID spectra. Metallicity ($Z$) is reported as the iron abundance [Fe/H]. \\
\tablenotemark{e} Derived using \texttt{isoclassify} with the corresponding $T_{\rm eff}$, $\log g$, and $Z$ as inputs. 
All other values originate from the TESS Input Catalog \citep{Stassun2019}.
\end{flushleft}
\end{table*}

\section{Planet Candidate Analysis}
\label{sec:pca}

In this section, we use the observations described above to derive revised stellar properties, transit shape parameters, and to quantify our confidence in the planetary nature of the targets in our sample.

\subsection{Stellar Properties}
\label{sec:isoclassify}

We obtained updated stellar parameters for the systems in our sample using the Python package \texttt{isoclassify} \citep{Huber2017}. We first 
ran \texttt{isoclassify} in direct mode using our spectroscopic parameters ($T_{\rm eff}$, $\log g$, and $Z$) along with Gaia DR3 parallaxes \citep{GaiaCollaboration2023} 
and 2MASS $JHK$ photometry \citep{Cutri2003}, adopting the $K$ band as the filter for estimating the bolometric flux, to obtain a luminosity constraint. Note that \texttt{isoclassify} assumes the input metallicity corresponds to [Fe/H]. For targets where only the mean stellar metallicity [M/H] was available, we adopt the approximation [Fe/H] $\approx$ [M/H]. The resulting luminosity constraint was then passed as an additional input to \texttt{isoclassify} in grid mode, as recommended by \citet{Huber2017}. In grid mode, we adopted the MESA 
Isochrones and Stellar Tracks (MIST; \citealt{Choi2016}) and accounted for extinction using the \texttt{mwdust} AllSky dust map 
\citep{Bovy2016}, as the majority of targets in our sample lie beyond 100~pc. This yielded revised estimates of the stellar radius ($R_{\star}$), 
mass ($M_{\star}$), and age for each host star. Following \citet{Tayar2022}, we propagate systematic uncertainties of 4.2$\%$ in $R_{\star}$ and 5 $\%$ in $M_{\star}$ in quadrature to the formal \texttt{isoclassify} uncertainties. We compared our results (Table \ref{tab:stellar_params}) with the TESS Input Catalog (TIC; \citealt{Stassun2019}), finding that our derived radii are consistent with the TIC values to within $1\sigma$. The TIC masses are systematically slightly lower, particularly at higher masses, but remain consistent at the $2\sigma$ level. This modest discrepancy is likely driven by the high metallicities of our sample stars; when solar metallicity is assumed, the TIC and \texttt{isoclassify} masses come into closer agreement.

\subsection{Light Curve Modeling}
\label{sec:lc_model}

\begin{table*}
\centering
\caption{Priors for the light curve model of each target}
\begin{tabular}{llllll}
\hline
TOI & $t_0$ - 2457000$~^a$ & $P^a$  & $a/R_*~^b$ & $b$ & $R_p/R_*$ \\
\hline
1701 & $\mathcal{N}(2940.058094, 0.000513)$ & $\mathcal{N}(1.334174, 0.000049)$ & $\mathcal{N}(6.09, 0.30)$ & $\mathcal{U}(0.0,1.2)$ & $\mathcal{U}(0.0,0.3)$ \\
2405 & $\mathcal{N}(2117.319524, 0.001520)$ & $\mathcal{N}(1.979257, 0.000090)$ & $\mathcal{N}(7.44, 0.78)$ & $\mathcal{U}(0.0,1.2)$ & $\mathcal{U}(0.0,0.3)$ \\
2688 & $\mathcal{N}(2146.495989, 0.005125)$ & $\mathcal{N}(2.141552, 0.000177)$ & $\mathcal{N}(5.27, 0.26)$ & $\mathcal{U}(0.0,1.2)$ & $\mathcal{U}(0.0,0.3)$ \\
3356 & $\mathcal{N}(3184.872344, 0.061272)$ & $\mathcal{N}(2.912245, 0.000170)$ & $\mathcal{N}(6.71, 0.30)$ & $\mathcal{U}(0.0,1.2)$ & $\mathcal{U}(0.0,0.3)$ \\
3694 & $\mathcal{N}(3613.875737, 0.090504)$ & $\mathcal{N}(2.540091, 0.012765)$ & $\mathcal{N}(10.13, 0.44)$ & $\mathcal{U}(0.0,1.2)$ & $\mathcal{U}(0.0,0.3)$ \\
4030 & $\mathcal{N}(2611.238191, 0.006271)$ & $\mathcal{N}(2.508989, 0.000092)$ & $\mathcal{N}(7.68, 0.38)$ & $\mathcal{U}(0.0,1.2)$ & $\mathcal{U}(0.0,0.3)$ \\
4128 & $\mathcal{N}(2581.375957, 0.012123)$ & $\mathcal{N}(1.979541, 0.000071)$ & $\mathcal{N}(7.12, 0.32)$ & $\mathcal{U}(0.0,1.2)$ & $\mathcal{U}(0.0,0.3)$ \\
4408 & $\mathcal{N}(2036.341758, 0.000803)$ & $\mathcal{N}(2.054238, 0.000059)$ & $\mathcal{N}(9.11, 0.69)$ & $\mathcal{U}(0.0,1.2)$ & $\mathcal{U}(0.0,0.3)$ \\
4478 & $\mathcal{N}(2422.543931, 0.006147)$ & $\mathcal{N}(2.758636, 0.000042)$ & $\mathcal{N}(7.09, 0.31)$ & $\mathcal{U}(0.0,1.2)$ & $\mathcal{U}(0.0,0.3)$ \\
5494 & $\mathcal{N}(3237.028071, 0.002174)$ & $\mathcal{N}(2.076035, 0.001085)$ & $\mathcal{N}(7.29, 0.31)$ & $\mathcal{U}(0.0,1.2)$ & $\mathcal{U}(0.0,0.3)$ \\
5638 & $\mathcal{N}(2640.771620, 0.005787)$ & $\mathcal{N}(1.003469, 0.000080)$ & $\mathcal{N}(3.98, 0.18)$ & $\mathcal{U}(0.0,1.2)$ & $\mathcal{U}(0.0,0.3)$ \\
5646 & $\mathcal{N}(3777.428807, 0.101078)$ & $\mathcal{N}(2.427721, 0.000225)$ & $\mathcal{N}(4.66, 0.20)$ & $\mathcal{U}(0.0,1.2)$ & $\mathcal{U}(0.0,0.3)$ \\
5872 & $\mathcal{N}(3368.040543, 0.020491)$ & $\mathcal{N}(2.242514, 0.000083)$ & $\mathcal{N}(6.36, 0.27)$ & $\mathcal{U}(0.0,1.2)$ & $\mathcal{U}(0.0,0.3)$ \\
6349 & $\mathcal{N}(3641.206975, 0.033679)$ & $\mathcal{N}(2.793470, 0.000132)$ & $\mathcal{N}(8.00, 0.37)$ & $\mathcal{U}(0.0,1.2)$ & $\mathcal{U}(0.0,0.3)$ \\
6823 & $\mathcal{N}(3857.134470, 0.010470)$ & $\mathcal{N}(2.841119, 0.000045)$ & $\mathcal{N}(7.02, 0.35)$ & $\mathcal{U}(0.0,1.2)$ & $\mathcal{U}(0.0,0.3)$ \\
6865 & $\mathcal{N}(3209.781682, 0.004844)$ & $\mathcal{N}(2.446566, 0.000184)$ & $\mathcal{N}(7.56, 0.69)$ & $\mathcal{U}(0.0,1.2)$ & $\mathcal{U}(0.0,0.3)$ \\
6968 & $\mathcal{N}(3317.216605, 0.001596)$ & $\mathcal{N}(2.348216, 0.000315)$ & $\mathcal{N}(6.73, 0.29)$ & $\mathcal{U}(0.0,1.2)$ & $\mathcal{U}(0.0,0.3)$ \\
7008 & $\mathcal{N}(2937.125821, 0.005256)$ & $\mathcal{N}(0.840691, 0.000010)$ & $\mathcal{N}(3.78, 0.24)$ & $\mathcal{U}(0.0,1.2)$ & $\mathcal{U}(0.0,0.3)$ \\
7028 & $\mathcal{N}(3585.610338, 0.003651)$ & $\mathcal{N}(2.459608, 0.000046)$ & $\mathcal{N}(8.11, 0.44)$ & $\mathcal{U}(0.0,1.2)$ & $\mathcal{U}(0.0,0.3)$ \\
7148 & $\mathcal{N}(3452.599906, 0.002495)$ & $\mathcal{N}(1.343259, 0.000043)$ & $\mathcal{N}(5.93, 0.28)$ & $\mathcal{U}(0.0,1.2)$ & $\mathcal{U}(0.0,0.3)$ \\
\hline
\end{tabular}
\label{tab:priors}
\vspace{0.05cm}
\footnotesize
\begin{flushleft}
\textbf{Notes.} $^a$ For the TESS-only light curve fits. Informed by the ephemeris reported on the ExoFOP website\textsuperscript{\ref{fn:exofop}}. \\ 
$^b$ Derived from propagating the uncertainties in $R_*$, $M_*$, and $P$ through Kepler's third law. 
For targets with ground-based transit light curves, the jitter prior is log($\sigma_\mathrm{systematic}$) = $\mathcal{{U}}({-6},{-2})$. For all targets, the TESS error scaling prior is $k$ = $\mathcal{{U}}({0.5},{1.5})$.
\end{flushleft} 
\end{table*}

We modeled all transit light curves using the \texttt{exoplanet} package, which integrates the \texttt{starry} forward model \citep{Luger2019} with the No U-Turn Sampler \citep[NUTS;][]{Hoffman2011} from \texttt{PyMC3} \citep{Salvatier2015} for sampling the posterior distribution. For each fit, we used 3500 tuning steps and 3500 draws. We assessed convergence using the Gelman-Rubin statistic, requiring $\hat{R} <$ 1.01 for all parameters. In our analysis, we first stitched together the TESS light curves from all sectors and fit the transits (after removing residual variability; see Section~\ref{sec:tess_dat}) with a linear ephemeris to determine the best-fit orbital period. We then phase-folded the TESS data on the best-fit period and performed a joint fit of the phase-folded TESS data with the ground-based transit light curves. All joint fits simultaneously accounted for both the transit signal and systematic effects present in the ground-based observations. We assumed circular orbits (i.e., zero eccentricity) for all validated planets in our final joint fits. We tested this assumption by performing fits on the TESS data with eccentricity (e) as a free parameter parametrized by $\sqrt{e}\cos{\omega}$ and $\sqrt{e}\sin{\omega}$. We found that the posterior for e was consistent with zero for all validated planets and thus adopted circular orbits in our final joint fits.  We also adopted a quadratic limb darkening law with coefficients fixed to values computed by \texttt{ExoTIC-LD} \citep{Grant2024} for each bandpass, drawing on the stellar parameters listed in Table \ref{tab:stellar_params}. Although one could instead place normal or uniform priors on the limb darkening coefficients, we have demonstrated in previous work \citep{GomezBarrientos2025, GomezBarrientos2026} that fixed and free limb darkening coefficients yield equivalent $R_p/R_\star$ posteriors at the typical signal-to-noise levels of the phased TESS photometry and ground-based light curves.

Our full light curve model consists of two components -- a transit model and a systematics model -- which we fit simultaneously. The transit model was parameterized by the semi-major axis in units of the stellar radius ($a/R_*$), the impact parameter ($b$), the transit epoch ($t_0$), and the orbital period ($P$). In the joint fits of the phase-folded TESS data and ground-based light curves, we treated $P$ as a free parameter with a Gaussian prior centered on the nominal value from the TESS-only fit and bounded by its uncertainties. This allowed the $P$ uncertainty to propagate into the other transit parameters without $P$ itself being meaningfully re-constrained by the joint-fit. For $a/R_*$, we adopted a Gaussian prior with a width derived from propagating the uncertainties in $R_{\star}$, $M_{\star}$, and the TESS-only $P$ through Kepler's third law. For $b$, we used a uniform prior from 0 to 1.2.  To probe potential wavelength-dependent transit depth variations, we fit an independent planet-to-star radius ratio ($R_p/R_*$) for each bandpass with a uniform prior from 0 to 0.3. For the TESS photometry, we included a rescaling factor ($k$) applied to the reported uncertainties to match the observed residual scatter (i.e., $\sigma = \sigma_{\mathrm{orig}} \cdot k$). We similarly added a jitter term in quadrature to the Poisson noise in the ground-based data ($\sigma^2 = \sigma_\mathrm{Poisson}^2 + \sigma_\mathrm{systematic}^2$). We list the astrophysical model and noise priors for each transit light curve fit in Table~\ref{tab:priors}.

To capture flux variations in the ground-based light curves driven by atmospheric and instrumental effects, our systematics model incorporated weighted linear contributions from comparison star light curves and a set of candidate covariates: airmass, PSF width, sky background, centroid offsets from the median position, and a linear trend in time. We selected the optimal subset of covariates for each ground-based light curve by minimizing the Bayesian Information Criterion \citep[BIC;][]{Schwarz1978} before proceeding to the joint fit with the phase-folded TESS data.

\subsection{Statistical Validation}
\label{sec:stat_val}

In the second stage of validation, we computed the final false positive probabilities for the 20 candidates that passed the steps described in Section~\ref{sec:candidate_sample}. We used \texttt{TRICERATOPS+} \citep{GomezBarrientos2025}, an updated version of \texttt{TRICERATOPS} \citep{Giacalone2021} that uses \texttt{PyTransit} \citep{Parviainen2015} to generate multi-band model light curves of different astrophysical scenarios. \texttt{TRICERATOPS} is a Bayesian framework that combines information about the shape of the transit signal measured by TESS and (when available) contrast sensitivity curves from high-resolution imaging with prior knowledge of stellar populations in the Milky Way to calculate a false positive probability (FPP) and a nearby false positive probability (NFPP) for each planet candidate. The FPP quantifies the probability that a transit signal does not originate from a planet transiting the target star, while the NFPP represents the probability that the transit signal originates from a resolved nearby star. \texttt{TRICERATOPS+} additionally incorporates information from multi-color ground-based transit photometry, which has a higher angular resolution than TESS and often a higher temporal resolution. As discussed in \citet{GomezBarrientos2025}, ground-based light curves can significantly reduce both the FPP and the NFPP for TESS planet candidates. For each candidate, we ran \texttt{TRICERATOPS+} 20 times and report the mean FPP and NFPP along with the 68$\%$ confidence interval, as recommended by \citet{Giacalone2021}.

\section{Vetting Results}
\label{sec:vetting_results}

In this section, we present the results of our analysis of individual planet candidates as described in Section~\ref{sec:pca}. Together with the TESS data, our ground-based observations statistically validate (FPP $<$ 0.015 and NFPP $< 10^{-3}$) all 20 candidates considered here. The data for each target are summarized across three figures: high-resolution imaging (Figure~\ref{fig:cc_grid}), TESS light curves (Figure~\ref{fig:tess_grid}), and ground-based light curves (Figure~\ref{fig:ground_grid}). The $1\sigma$ uncertainties in $R_p/R_*$ for each bandpass are indicated by the shaded regions in Figure~\ref{fig:tess_grid} and Figure~\ref{fig:ground_grid}. The planet parameters from our light curve fits are presented in Table~\ref{tab:posterior}. The complete sample is shown in Figure~\ref{fig:neptunes_sample}.

\begin{figure*}
    \centering
    \includegraphics[width=0.95\linewidth]{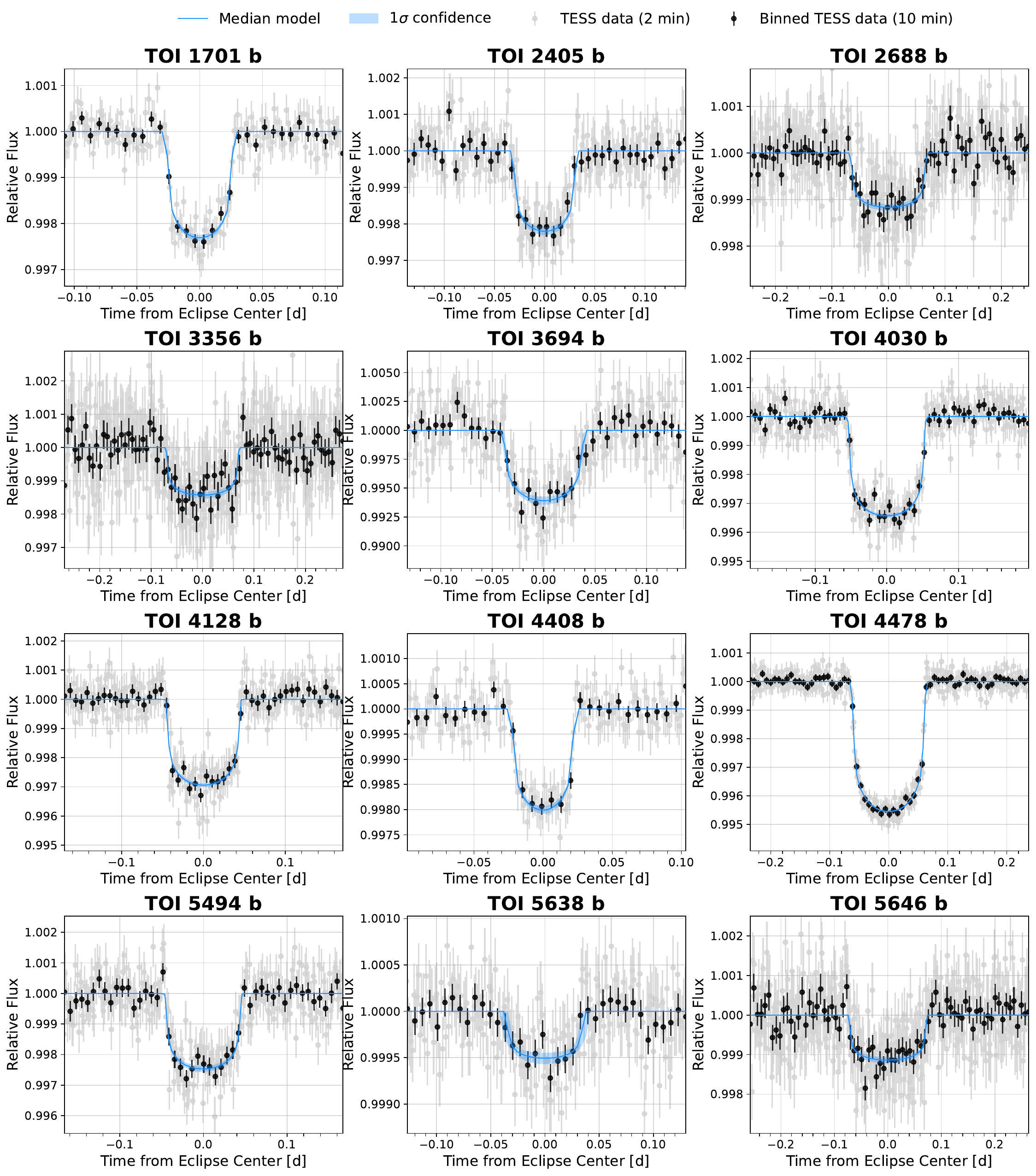}
    \caption{Phase-folded TESS light curves of our validated targets. The data are binned in 2 minute (light grey circles) and 10 minute (black circles) intervals. We overplot the median model from our light curve fit as a blue line along with the shaded 68$\%$ confidence interval.}
    \label{fig:tess_grid}
\end{figure*}

\begin{figure*}
	\figurenum{2}
    \centering
    \includegraphics[width=0.95\linewidth]{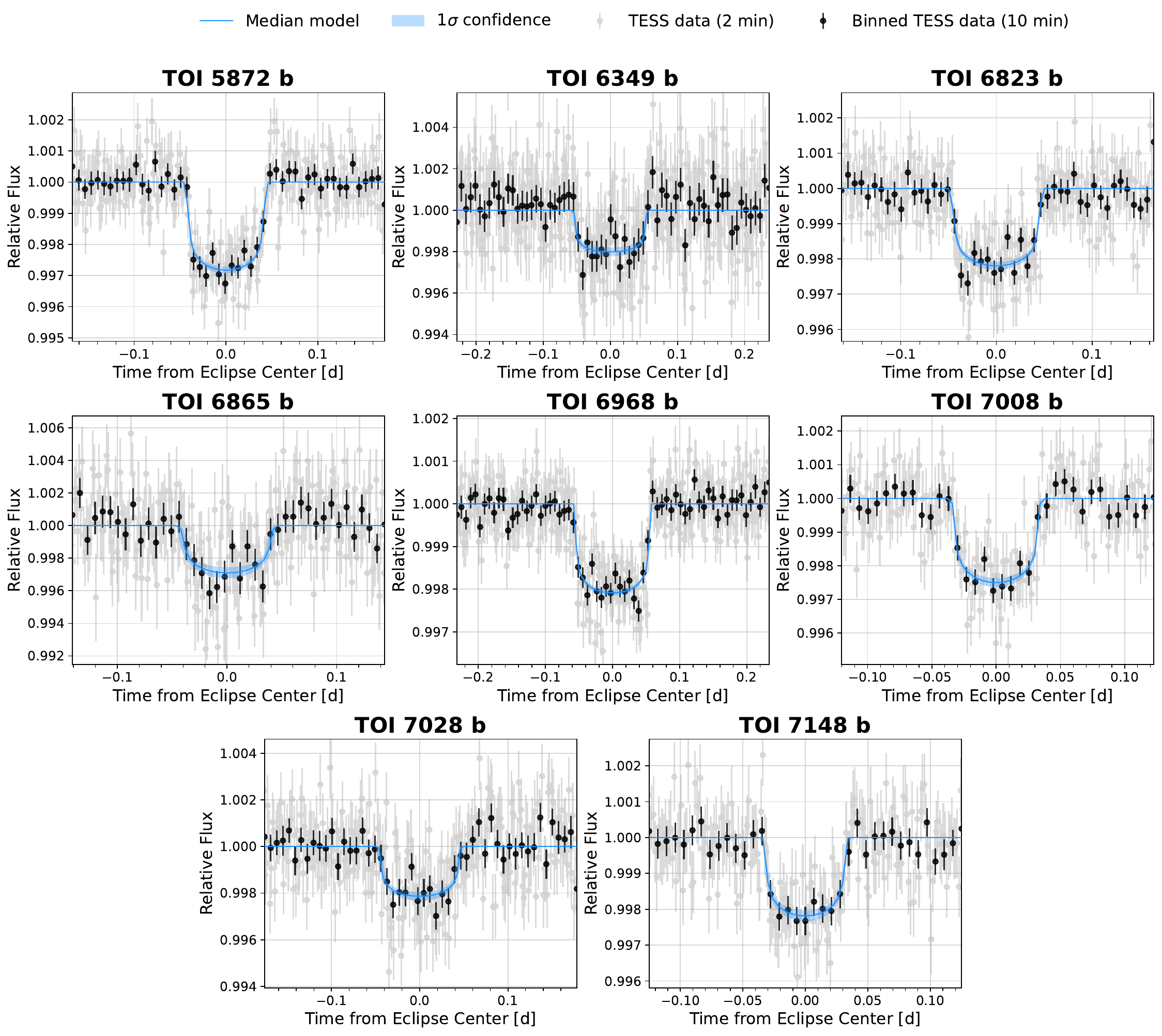}
    \caption{(Continued)}
\end{figure*}

\begin{figure*}
    \centering
    \includegraphics[width=0.95\linewidth]{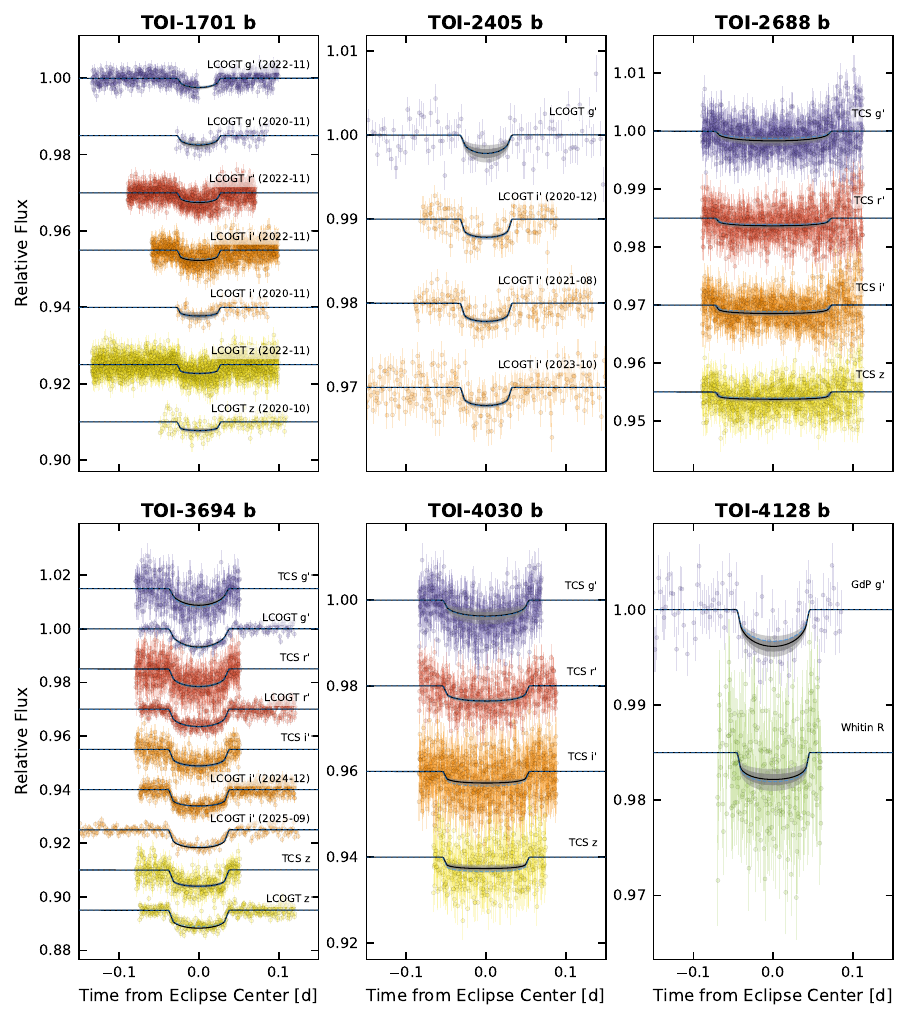}
    \caption{Multi-color ground-based light curves of our validated targets. Data are color-coded by broadband filter. The black curve shows the median model from the global fit, with shaded regions indicating the 68$\%$ (dark grey) and 95$\%$ (light grey) confidence intervals. The dashed blue curve shows the best-fit TESS transit model projected into each broadband filter using the corresponding limb darkening coefficients.}
    \label{fig:ground_grid}
\end{figure*}

\begin{figure*}
	\figurenum{3}
    \centering
    \includegraphics[width=0.95\linewidth]{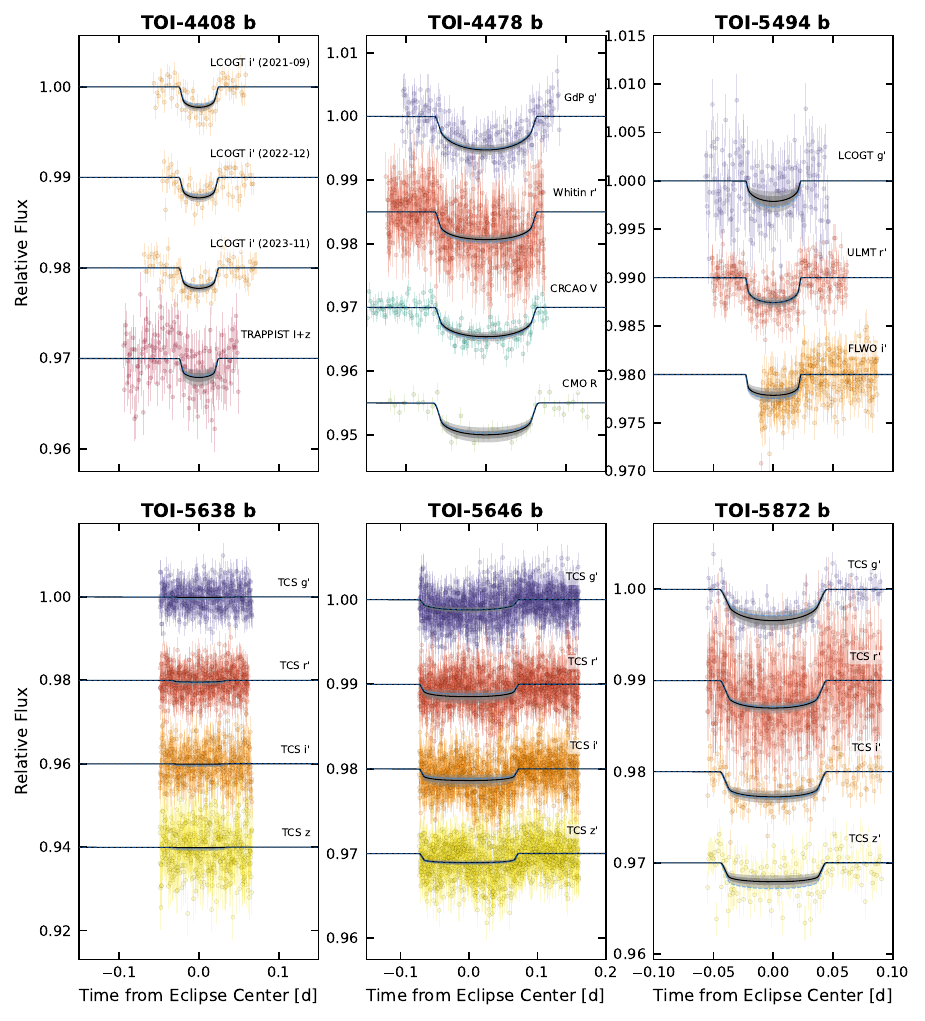}
    \caption{(Continued)}
\end{figure*}

\begin{figure*}
	\figurenum{3}
    \centering
    \includegraphics[width=0.95\linewidth]{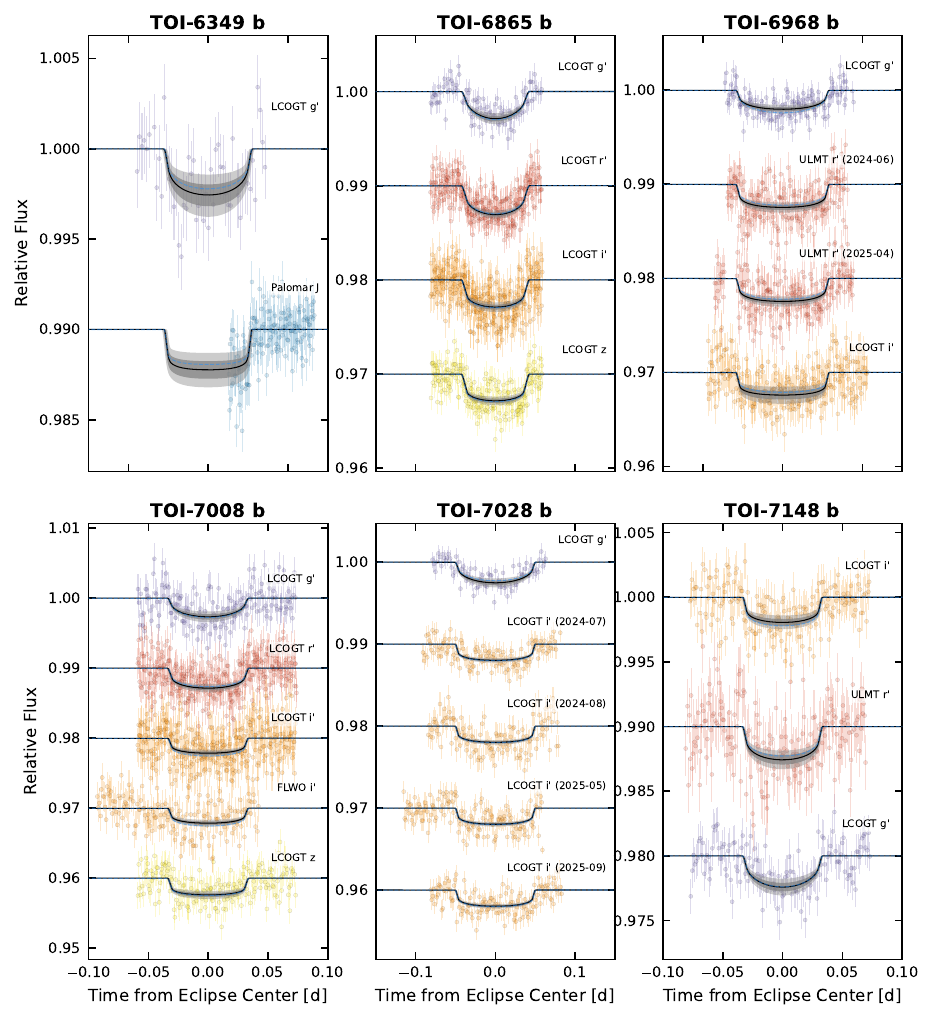}
    \caption{(Continued)}
\end{figure*}

\begin{figure*}
    \centering
    \includegraphics[width=0.95\textwidth]{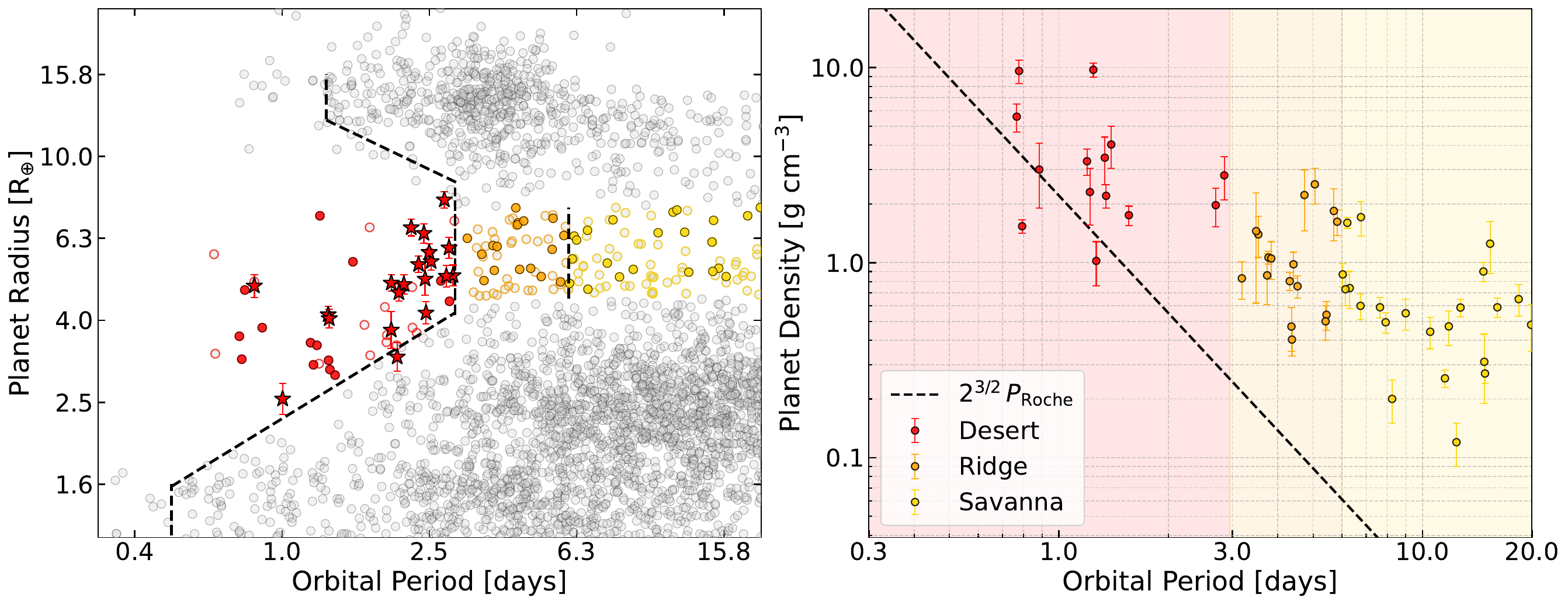}
    \caption{\textit{Left}: The Neptune desert and ridge boundaries from \citet{Castro-Gonzalez2024} (black dashed lines) overlaid on the confirmed exoplanet population orbiting FGK-type host stars (grey circles; NASA Exoplanet Archive, June 2026; \citealt{Christiansen2025}). Planets residing within the desert, ridge, and savanna are shown in red, orange, and gold, respectively. Filled circles indicate planets with a radius and mass precision better than 20\%. Our validated sample of planets is shown as red stars.
    \textit{Right}: Bulk density as a function of orbital period for confirmed Neptune-sized planets with radius and mass precision better than 20$\%$, color-coded by their location within the Neptunian landscape. Under high-eccentricity migration, planets are expected to circularize at a semi-major axis that is twice their periastron distance, the minimum value of which is set by the Roche limit \citep{Rappaport2013}. The dashed black line marks the orbital period corresponding to twice the Roche limit, $2^{3/2}\,P_{\rm Roche}$.}
    \label{fig:neptunes_sample}
\end{figure*}

\subsection{TOI-1701}

TOI-1701.01 is a planet candidate ($R_p \approx 4.1\,R_\earth$) on a 1.3 day orbit around a metal-rich ([M/H] $\approx$ 0.28) K-type star. It was first detected by the Quick-Look Pipeline \citep[QLP;][]{Huang2020, Huang2020b, Kunimoto2021}, which uses a box-least squares \citep{Kovacs2002} transit search algorithm. The adaptive optics (AO) observations from Palomar/PHARO in the $H$-continuum and Brackett-$\gamma$ filters reveal a stellar companion $2.25\arcsec~$ from the target star (TIC 274215536), which is 6.8 and 6.7 magnitudes fainter than the target in the $H$-continuum ($\sim$1560--1600\,nm) and Brackett-$\gamma$ ($\sim$2130--2178\,nm) filters, respectively. A complete eclipse of this companion would produce at most $\sim$1901 ppm and $\sim$1948 ppm of diluted flux in the $H$-continuum and Brackett-$\gamma$ bands, respectively, both falling more than 250 ppm short of the 2200 ppm transit signal detected by TESS. Furthermore, since the companion is brighter at longer wavelengths, it contributes less flux in the TESS bandpass ($\sim$600--1000\,nm) and thus the corresponding TESS upper limit would be $<$1901 ppm. This companion is therefore too faint to be the source of the observed TESS transit signal. Independent of the AO constraints, the TESS light curve (Sectors 60 and 73) shows a U-shaped transit, while the ground-based transit light curves show that the transit depths in $g', r', i', z_s$ are consistent with the TESS transit depth at $2\sigma$, showing no evidence of chromaticity. Using \texttt{TRICERATOPS+}, we obtained a FPP of 8.0 $\times 10^{-7}$ (68$\%$ confidence interval of 5.7 $\times 10^{-8}$ to 1.1 $\times 10^{-5}$) and a NFPP of zero.

\subsection{TOI-2405}

TOI-2405.01 is a planet candidate ($R_p \approx 3.8\,R_\earth$) on a 2.0-day orbit around a faint ($V$=13.9) K-type star. The candidate was first flagged by the SPOC pipeline \citep{Jenkins2010, Jenkins2020}, which uses an adaptive noise-compensating matched transit search filter. No bright nearby ($<3.0\arcsec$) stellar companions are detected in the SOAR/HRCam speckle image in $I$ band. The TESS light curve (Sectors 30, 69, and 97) exhibits a U-shaped transit signal, while the ground-based light curves confirm that the transit signal originates from the target star. Furthermore, they show that the transit depths in $g'$ and $i'$ are both consistent with TESS at $1\sigma$. Running \texttt{TRICERATOPS+} on these observations yields an FPP of 2.6 $\times 10^{-3}$ (68$\%$ confidence interval of 2.0 $\times 10^{-3}$ to  3.5 $\times 10^{-3}$). The NFFP is zero, since the transit event is seen around the target star (TIC 231297123). 

\subsection{TOI-2688}

TOI-2688.01 is a planet candidate ($R_p \approx 4.9\,R_\earth$) orbiting a metal-rich ([M/H] $\approx$ 0.47) G-type star every 2.1 days. It was first identified by the QLP-FAINT pipeline \citep{Kunimoto2022}. The SOAR/HRCam speckle image in the $I$ filter shows no bright nearby ($<3.0\arcsec$) stellar companions. The TESS light curve (Sector 31) shows a U-shaped transit signal, while the ground-based light curves show that the signal originates from the target star and that the transit depths in $g', r', i', z_s$ are consistent with the TESS depth at $1\sigma$. Using \texttt{TRICERATOPS+}, we find a FPP of 2.2 $\times 10^{-6}$ (68$\%$ confidence interval of 2.2 $\times 10^{-8}$ to  2.0 $\times 10^{-4}$) and a NFPP of zero, since the transit event is detected around the target star (TIC 98728690).

\subsection{TOI-3356}

TOI-3356.01 is a planet candidate ($R_p \approx 5.1\,R_\earth$) orbiting a faint ($V$=12.8) metal-rich ([M/H] $\approx$ 0.42) G-type star every 2.9 days. It was first identified as a community TESS object of interest \citep[CTOI;][]{Guerrero2021} by \citet{Montalto2020} using the DIAmante\footnote{\url{https://archive.stsci.edu/hlsp/diamante}} pipeline and subsequently elevated to TOI status after further analysis by the QLP-FAINT pipeline \citep{Kunimoto2022}. The SOAR/HRCam speckle image in the $I$ filter shows no bright nearby ($<3.0\arcsec$) stellar companion. The phase-folded TESS light curve (Sectors 69 and 96) shows a flat-bottomed transit signal. The contrast sensitivity curve from SOAR/HRCam and the phase-folded TESS data yield a FPP of $7.2 \times 10^{-4}$ and a 68$\%$ confidence interval of  (5.5 $\times 10^{-4}$, 9.2 $\times 10^{-4}$). We also find a low NFPP of $2.7 \times 10^{-4}$ and a 68$\%$ confidence interval of  (2.6 $\times 10^{-4}$, 2.7 $\times 10^{-4}$). The NFPP of this target is low because only two other stars (TIC 229117804 and TIC 229138585) fall within the TESS aperture, both of which lie $>34\arcsec~$ away and are more than 5.9 magnitudes fainter in the TESS band than the target star.

\subsection{TOI-3694}

TOI-3694.01 is a planet candidate ($R_p \approx 5.5\,R_\earth$) around a moderately metal-rich (M/H] $\approx$ 0.10) K-type star on a 2.5 day orbit. It was first identified by the QLP-FAINT pipeline \citep{Kunimoto2022}. There are no bright nearby ($<1.2\arcsec$) stellar companions detected in the Gemini/'Alopeke speckle image at $832\,\mathrm{nm}$. The phase-folded TESS data (Sector 85) show a U-shaped transit signal, while the ground-based transit light curves show that the transit event occurs around the target star (TIC 470822809). Furthermore, the ground-based data show that the transit depths in $g', r', i', z_s$ are consistent with TESS at $2\sigma$. Using \texttt{TRICERATOPS+}, we obtained an FPP $5.8 \times 10^{-4}$ (68$\%$ confidence interval of $6.4 \times 10^{-5}$ to $5.3 \times 10^{-3}$) and a NFPP of zero.

\subsection{TOI-4030}

TOI-4030.01 is a planet candidate ($R_p \approx 5.8\,R_\earth$) orbiting a faint ($V$=13.9) metal-rich ([Fe/H] $\approx$ 0.16) G-type star every 2.5 days. It was first identified by the QLP-FAINT pipeline \citep{Kunimoto2022} and was recently validated by \citet{Lafarga2026} with the machine learning model RAVEN \citep{Hadjigeorghiou2025}. There are no bright nearby stellar companions, as shown by the Palomar/PHARO AO image in the $K$-continuum filter. The TESS data (Sectors 48-60, 73-75, and 77-86) indicate that the transit signal is flat bottomed. Additionally, the ground-based light curves show that the transit event is on-target and that the transit depths in the $g', r', i', z_s$ broadband filters are consistent with the TESS signal at $2\sigma$. Using  \texttt{TRICERATOPS+}, we calculated a FPP of $3.3 \times 10^{-4}$ (68$\%$ confidence interval of $2.2 \times 10^{-5}$ to $4.8 \times 10^{-3}$) and a NFPP of zero, since there are no other resolved stars inside of the optimal apertures of the ground-based light curves. In addition to independently validating this system, the results from our analysis are consistent with but improve the results of \citet{Lafarga2026}. By incorporating ground-based transit light curves and stellar spectra, we recover stellar and planetary parameters that agree with theirs while substantially tightening the associated uncertainties. For example, our measurement of planet-to-star radius ratio $R_p/R_* = 0.0537 \pm 0.0005$ agrees with their value of $R_p/R_* = 0.0540 \pm 0.0019$ \citep{Lafarga2026}, but with a reduction in uncertainty of $\sim 4\times$.

\subsection{TOI-4128}

TOI-4128.01 is a planet candidate ($R_p \approx 4.9\,R_\earth$) around a modestly metal-rich (M/H] $\approx$ 0.11) G-type star on a 2.0 day orbit. It was originally detected by the QLP-FAINT pipeline \citep{Kunimoto2022}. The high-resolution speckle image from SAI in the $I$ band shows that there are no bright nearby $<1 \arcsec$) stellar companions. The TESS data (Sectors 47, 53, 59, 60, 73, and 74) shows a U-shaped transit signal and the ground-based light curve observations confirm that the transit signal originates from the target star (TIC 137420801). The ground-based transit observations also show that the transit depths across $g'$ and $R$ are consistent with the TESS transit depth at $2\sigma$. Incorporating these observations into \texttt{TRICERATOPS+}, we find a FPP of $1.0 \times 10^{-3}$ (68$\%$ confidence interval of $6.7 \times 10^{-4}$ to $1.5 \times 10^{-3}$) and a NFPP of zero.

\subsection{TOI-4408}

TOI-4408.01 is a planet candidate ($R_p \approx 3.2\,R_\earth$) transiting a K-type star every 2.1 days. It was originally detected by the SPOC pipeline \citep{Jenkins2010, Jenkins2020}. The Gemini/'Alopeke speckle image at $832\,\mathrm{nm}$ shows that the target star has no bright nearby ($<1.2\arcsec$) stellar companions. The TESS data (Sectors 27-32, 34-39, 61-69, 87-90, and 93-98) show a U-shaped transit signal and the ground-based light curves indicate that the transit signal originates from the target star (TIC 260189643). Additionally, the transit depths in $i'$ and $I+z$ are consistent with the TESS transit depth at $2\sigma$. With \texttt{TRICERATOPS+}, we obtained a FPP of $2.9 \times 10^{-3}$ (68$\%$ confidence interval of $2.0 \times 10^{-3}$ to $4.3 \times 10^{-3}$) and a NFPP of zero.

\subsection{TOI-4478}

TOI-4478.01 is a planet candidate ($R_p \approx 7.8\,R_\earth$) around a metal-rich ([Fe/H] $\approx$ 0.24) G-type star on a 2.8 day orbit. It is among the highest-priority TESS targets for the Ariel mission \citep{Tinetti2022} and was originally identified as a community TESS object of interest \citep[CTOI;][]{Guerrero2021} by \citet{Olmschenk2021}. Later, it was elevated to TOI status after analysis with the SPOC pipeline \citep{Jenkins2010, Jenkins2020}. High-resolution speckle imaging from SAI in the $I$ band reveals that there are no bright stellar companions within $1\arcsec~$ of the target star. The TESS light curve (Sectors 41, 55, 56, 75, 76, 82, 83) shows a U-shaped transit signal, while the ground-based light curves show that the transit originates from the target star (TIC 233823679). We find that the transit depths across $g', V, r'$ and $R$ are consistent with the TESS depth at $2\sigma$. Using \texttt{TRICERATOPS+}, we obtained a FPP of $1.6 \times 10^{-7}$ (68$\%$ confidence interval of $1.2 \times 10^{-8}$ to $2.1 \times 10^{-6}$) and a NFPP of zero, since the transit event is detected on-target. 

\subsection{TOI-5494}

TOI-5494.01 is a planet candidate ($R_p \approx 4.7\,R_\earth$) orbiting a metal-rich ([M/H] $\approx$ 0.32) G-type star every 2.1 days. It was first detected by the QLP-FAINT pipeline \citep{Kunimoto2022}. The SAI speckle image in the $I$ band shows no nearby ($<2\arcsec$) stellar companions. The TESS data (Sectors 71 and 72) show a flat-bottom transit signal and the ground-based light curves show that the transit event is on-target. The ground-based light curves also show that the transit depths in $g', r', i'$ are consistent with the TESS transit depth at $1\sigma$. With these observations as input, we calculated a FPP of $1.1 \times 10^{-3}$ (68$\%$ confidence interval of $7.7 \times 10^{-4}$ to $1.6 \times 10^{-3}$) and a NFPP of zero. 

\subsection{TOI-5638}

TOI-5638.01 is a planet candidate ($R_p \approx 2.6\,R_\earth$) around a metal-rich ([M/H] $\approx$ 0.38) G-type star on a 1.0 day orbit. It was first identified by the QLP-FAINT pipeline 
\citep{Kunimoto2022}. There are no bright nearby ($<1.2\arcsec$) stellar companions seen in the high-resolution speckle image from Gemini/'Alopeke at $832\,\mathrm{nm}$ and the 
phase-folded TESS data (Sectors 49 and 76) show a U-shaped transit signal. None of the available ground-based light curves were able to detect the shallow 457 ppm transit signal seen by TESS around the target star (TIC 154258295), as this is below the photometric precision achieved from the ground. However, they do rule out deep transit events around the nearby stars TIC 154258292, TIC 154258294, TIC 154258286, TIC 154258291, TIC 154258296, and TIC 154258297. Since a blend scenario would require a deeper transit around any faint nearby stars, the absence of such a signal indicates that the transit must occur around the brighter target star. Using the Gemini/'Alopeke contrast sensitivity curve and the TESS data as input to \texttt{TRICERATOPS+}, we find that this target can be statistically validated even with no ground-based light curves. Including the ground-based light curves further strengthens this result, giving a FPP of $5.4 \times 10^{-3}$ (68$\%$ confidence interval of $5.2 \times 10^{-3}$ to $5.7 \times 10^{-3}$) and a NFPP of zero. 

\subsection{TOI-5646}

TOI-5646.01 is a planet candidate ($R_p \approx 6.5\,R_\earth$) orbiting a metal-rich ([M/H] $\approx$ 0.36) F-type star with an orbital period of 2.4 days. It was first detected by the QLP-FAINT pipeline \citep{Kunimoto2022} and recently confirmed by radial velocity measurements, with a reported mass of $45.93^{+4.46}_{-4.41}\,M_\oplus$ \citep{Mancini2026}. The Palomar/PHARO AO image in the $K$-continuum filter shows that there are no nearby stellar companions ($<9.5\arcsec$). The phase-folded TESS light curve (Sector 91) shows a flat bottom transit signal, while the ground-based TCS light curves show that the transit event occurs on-target and that the transit depths across $g', r', i', z_s$ are consistent with the TESS depth at $2\sigma$. Using \texttt{TRICERATOPS+}, we find a FPP of $2.2 \times 10^{-4}$ (68$\%$ confidence interval of $4.1 \times 10^{-5}$ to $1.1 \times 10^{-3}$) and a NFPP of zero, since the only star in the optimal ground-based apertures is the target star (TIC 351599985).

\subsection{TOI-5872}

TOI-5872.01 is a planet candidate ($R_p \approx 6.7\,R_\earth$) orbiting a faint ($V$=12.8) metal-rich ([M/H] $\approx$ 0.17) G-type star every 2.2 days. It was identified by the QLP-FAINT pipeline \citep{Kunimoto2022}. The SAI speckle image in the $I$ band shows that there are no bright nearby ($<1.6\arcsec$) stellar companions. The TESS data (Sectors 76, 82, and 83) show a flat bottom transit signal. Furthermore, the TCS light curves show that the transit event is on-target and that the depths of the transit signal in  $g', r', i', z_s$ are consistent with TESS at $2\sigma$. Our \texttt{TRICERATOPS+} analysis resulted in a FPP of $5.8 \times 10^{-3}$ (68$\%$ confidence interval of $2.3 \times 10^{-3}$ to $1.3 \times 10^{-2}$). The NFPP is zero since there are no other stars inside of the optimal apertures of the ground-based light curves.

\subsection{TOI-6349}

TOI-6349.01 is a planet candidate ($R_p \approx 5.1\,R_\earth$) orbiting a faint ($V$=13.1) metal-rich ([M/H] $\approx$ 0.34) F-type star every 2.8 days. It was first identified by the QLP-FAINT pipeline \citep{Kunimoto2022}. The SAI speckle image in the $I$ band shows that the target star does not have any bright nearby ($<1.6\arcsec$) stellar companions. The TESS light curve (Sector 86) shows a flat-bottomed transit signal. Additionally, the ground-based light curves show that the transit event is on-target and that the transit signals in $g'$ and $J'$ are consistent with the TESS signal at $1\sigma$. Using these observations as input to \texttt{TRICERATOPS+}, we find a FPP of $7.8 \times 10^{-3}$ (68$\%$ confidence interval of $6.2 \times 10^{-3}$ to $9.7 \times 10^{-3}$) and a NFFP of zero, as there are no other stars inside the optimal apertures of the ground-based light curves.

\subsection{TOI-6823}

TOI-6823.01 is a planet candidate ($R_p \approx 6\,R_\earth$) transiting a faint ($V$=13) G-type star every 2.8 days. It was first identified as a community TESS object of interest \citep[CTOI;][]{Guerrero2021} by \citet{Melton2024} and later elevated to TOI status after further analysis with the QLP-FAINT pipeline \citep{Kunimoto2022}. The SOAR/HRCam speckle image in $I$ band shows that there are no bright stellar companions within $3\arcsec$ of the target star. The TESS light curve (Sectors 94, 95, and 96) shows a flat-bottomed transit signal. Using the SOAR/HRCam contrast sensitivity curve and the phase-folded TESS light curve, we find a FPP of $6.5 \times 10^{-5}$ (68$\%$ confidence interval of $3.9 \times 10^{-5}$ to $1.1 \times 10^{-4}$) and a NFFP of $4.5 \times 10^{-18}$ (68$\%$ confidence interval of $4.0 \times 10^{-18}$ to $5.1 \times 10^{-18}$). The NFPP of this target is also low because only two other stars (TIC 650306075 and TIC 650306074) fall inside of the TESS aperture, both of which lie $>21\arcsec~$ away and are more than 5.6 magnitudes fainter in the TESS band than the target star.

\subsection{TOI-6865}

TOI-6865.01 is a planet candidate ($R_p \approx 5.\,R_\earth$) orbiting a faint ($V$=13.9) K-type star every 2.4 days. It was identified by the QLP-FAINT pipeline \citep{Kunimoto2022}. There are no nearby stellar companions detected in the WIYN/NESSI speckle image at $832\,\mathrm{nm}$. The phase-folded TESS light curve (Sector 70) shows a flat-bottomed transit signal. Furthermore, the LCOGT light curves show that the transit depth is consistent at $1\sigma$ across different broadband filters. Incorporating the WIYN/NESSI contrast sensitivity curve, the phase-folded TESS data, and the ground-based light curves, we find a FPP of $4.2 \times 10^{-3}$ with a corresponding 68$\%$ confidence interval of ($2.3 \times 10^{-3}$, $7.8 \times 10^{-3}$). Since there are no resolved stars inside the optimal apertures of the LCOGT light curves, the NFPP is zero.

\subsection{TOI-6968}

TOI-6968.01 is a planet candidate ($R_p \approx 5.5\,R_\earth$) orbiting a metal-rich ([M/H] $\approx$ 0.36) G-type star every 2.3 days. It was originally identified by the SPOC pipeline \citep{Jenkins2010, Jenkins2020}. The Palomar/PHARO AO image in the $K$-continuum filter shows no evidence of any nearby ($<3.6\arcsec$) stellar companions. The TESS light curve (Sectors 74, 75, 80, and 81) shows a flat-bottomed transit signal. Additionally, the ground-based light curves detect the transit event on-target (TIC 121990418) and show that the transit depth is consistent at $2\sigma$ across the $g'$, $r'$, $i'$ and $TESS$ filters. Using these data as input for \texttt{TRICERATOPS+}, we find a FPP of $1.3 \times 10^{-3}$ with a corresponding 68$\%$ confidence interval of ($6.7 \times 10^{-4}$, $2.6 \times 10^{-3}$). Since the transit is detected around the target star, the NFPP is zero.

\subsection{TOI-7008}

TOI-7008.01 is a planet candidate ($R_p \approx 4.8\,R_\earth$) orbiting a faint ($V$=13.6) late K/early G-type star every 20.2 hours. It was first identified by the QLP-FAINT pipeline \citep{Kunimoto2022} and was also recently validated by \citet{Lafarga2026} using the machine learning model RAVEN \citep{Hadjigeorghiou2025}. The Gemini/'Alopeke speckle image at $832\,\mathrm{nm}$ shows that the target star has no bright nearby ($<1.2\arcsec$) stellar companions. The TESS data (Sectors 40, 47, and 48) show a flat bottom transit signal, while the ground-based light curves detect the transit event on-target and demonstrate that the transit depth across the $g', r', i', z_s$ filters is consistent with the TESS signal at $2\sigma$. With these observations, we find a FPP of $4.0 \times 10^{-3}$ and a corresponding 68$\%$ confidence interval of ($3.2 \times 10^{-3}$, $4.9 \times 10^{-3}$). Since there are no other stars besides the target star in the optimal apertures of the ground-based light curves, the NFPP is zero. Our results agree with those of \citet{Lafarga2026}, while offering improved precision. The inclusion of additional TESS sectors and ground-based light curves, tightens the system parameters. For example, our planet-to-star radius ratio $R_p/R_* = 0.0466 \pm 0.0010$ agrees with their value of $R_p/R_* = 0.0476 \pm 0.0018$, but is $\sim2\times$ more precise.

\subsection{TOI-7028}

TOI-7028.01 is a planet candidate ($R_p \approx 4.1\,R_\earth$) transiting a faint ($V$=13.6) G-type star every 2.5 days. It was first detected by the QLP-FAINT pipeline \citep{Kunimoto2022}.The WIYN/NESSI speckle image at $832\,\mathrm{nm}$ shows no nearby ($<1.2\arcsec$) stellar companions. The TESS data (Sectors 84, 85, and 86) show an achromatic flat-bottomed transit signal. As shown in Figure~\ref{fig:ground_grid}, the transit signals in the LCOGT $i'$ and $g'$ light curves are consistent with the TESS signal at $2\sigma$. Incorporating these data into \texttt{TRICERATOPS+}, we find a FPP of $3.2 \times 10^{-3}$ and a 68$\%$ confidence interval of ($2.4 \times 10^{-3}$, $4.1 \times 10^{-3}$). Since the LCOGT observations detected the transit event around the target star (TIC 416195843), the NFPP is zero.

\subsection{TOI-7148}

TOI-7148.01 is a planet candidate ($R_p \approx 4\,R_\earth$) orbiting a faint ($V$=12.9) metal-rich ([M/H] $\approx$ 0.26) G-type star every 1.3 days. It was originally identified as a community TESS object of interest \citep[CTOI;][]{Guerrero2021} by \citet{Montalto2023} and subsequently elevated to TOI status after further analysis with the QLP-FAINT pipeline \citep{Kunimoto2022}. The WIYN/NESSI speckle image in the $z$ filter shows no evidence of nearby ($<1.2\arcsec$) stellar companions. The TESS data (Sector 79) show a flat-bottomed transit signal. Additionally, the LCOGT-SAAO, ULMT, and LCOGT-CTIO light curves show that the transit signal originates from the target star (TIC 351599985/TOI-7148) and that the transit depth is achromatic at $2\sigma$. Using the WIYN/NESSI contrast sensitivity curve, the TESS data, and ground-based light curves as inputs to \texttt{TRICERATOPS+}, we estimate a FPP of $1.1 \times 10^{-3}$, with a 68$\%$ confidence interval of ($7.8 \times 10^{-4}$, $1.6 \times 10^{-3}$). The NFPP is zero, since there are no resolved stars inside the optimal apertures (see Table~\ref{tab:glcs}) of the ground-based light curves.

\begin{table*}[]
\centering
\caption{Posterior results from the joint fit of the TESS and ground-based light curves.}
\fontsize{7.5pt}{7.5pt}\selectfont
\begin{tabular}{lllrllllrr}
\hline
TOI & $t_0$-2457000\tablenotemark{\scriptsize a} & $P$\tablenotemark{\scriptsize b} & $a/R_*$ & $b$ & $i$ & $R_p/R_*$\tablenotemark{\scriptsize c} & $R_p$ & $T_\mathrm{eq}$\tablenotemark{\scriptsize d} & ESM\tablenotemark{\scriptsize e}  \\ 
    & (BTJD)        & (days)                                  &         &     &(deg) &          & ($R_\oplus$) & (K)
\\ \hline
    1701~b & $2940.058340_{-0.000263}^{+0.000266}$ & $1.334172_{-0.000002}^{+0.000002}$ & $6.15_{-0.25}^{+0.25}$ & $0.69_{-0.04}^{+0.03}$ & $83.60_{-0.58}^{+0.58}$ & $0.0471_{-0.0008}^{+0.0008}$ & $4.10_{-0.19}^{+0.20}$ & $1424$ & $31$ \\
    2405~b & $2117.319749_{-0.001043}^{+0.001101}$ & $1.979259_{-0.000002}^{+0.000001}$ & $7.54_{-0.68}^{+0.73}$ & $0.70_{-0.09}^{+0.06}$ & $84.70_{-1.10}^{+1.10}$ & $0.0458_{-0.0012}^{+0.0012}$ & $3.77_{-0.37}^{+0.39}$ & $1020$ & $13$ \\
    2688~b & $2146.491583_{-0.001105}^{+0.001087}$ & $2.141552_{-0.000054}^{+0.000053}$ & $4.83_{-0.12}^{+0.18}$ & $0.10_{-0.07}^{+0.10}$ & $88.80_{-1.16}^{+0.84}$ & $0.0317_{-0.0008}^{+0.0008}$ & $4.87_{-0.25}^{+0.26}$ & $1753$ & $11$ \\
    3356~b & $3184.871001_{-0.001195}^{+0.001155}$ & $2.912240_{-0.000005}^{+0.000005}$ & $6.67_{-0.13}^{+0.12}$ & $0.15_{-0.10}^{+0.12}$ & $88.73_{-1.03}^{+0.88}$ & $0.0350_{-0.0013}^{+0.0013}$ & $5.12_{-0.30}^{+0.30}$ & $1559$ & $7.8$ \\
    3694~b & $3613.893752_{-0.001477}^{+0.001376}$ & $2.540118_{-0.000005}^{+0.000005}$ & $10.15_{-0.41}^{+0.45}$ & $0.48_{-0.09}^{+0.06}$ & $87.32_{-0.49}^{+0.58}$ & $0.0731_{-0.0011}^{+0.0011}$ & $5.53_{-0.26}^{+0.26}$ & $993$ & $23$ \\
    4030~b & $2611.235973_{-0.000452}^{+0.000445}$ & $2.508988_{-0.000002}^{+0.000002}$ & $7.59_{-0.19}^{+0.12}$ & $0.18_{-0.12}^{+0.11}$ & $88.68_{-0.90}^{+0.88}$ & $0.0537_{-0.0005}^{+0.0005}$ & $5.83_{-0.28}^{+0.27}$ & $1426$ & $10$ \\
    4128~b & $2581.369054_{-0.000365}^{+0.000359}$ & $1.979559_{-0.000002}^{+0.000002}$ & $7.16_{-0.18}^{+0.11}$ & $0.17_{-0.11}^{+0.11}$ & $88.67_{-0.96}^{+0.89}$ & $0.0499_{-0.0006}^{+0.0006}$ & $4.91_{-0.22}^{+0.23}$ & $1414$ & $15$ \\
    4408~b & $2036.341018_{-0.000405}^{+0.000409}$ & $2.054243_{-0.000001}^{+0.000001}$ & $9.36_{-0.62}^{+0.64}$ & $0.78_{-0.04}^{+0.03}$ & $85.24_{-0.56}^{+0.53}$ & $0.0453_{-0.0011}^{+0.0011}$ & $3.24_{-0.25}^{+0.26}$ & $1011$ & $7.1$ \\
    4478~b & $2422.544011_{-0.000214}^{+0.000212}$ & $2.758639_{-0.000001}^{+0.000001}$ & $7.19_{-0.17}^{+0.09}$ & $0.17_{-0.11}^{+0.11}$ & $88.65_{-0.91}^{+0.91}$ & $0.0619_{-0.0003}^{+0.0003}$ & $7.83_{-0.35}^{+0.35}$ & $1440$ & $32$ \\
    5494~b & $3237.029140_{-0.000861}^{+0.000816}$ & $2.075881_{-0.000060}^{+0.000062}$ & $7.31_{-0.22}^{+0.18}$ & $0.20_{-0.13}^{+0.12}$ & $88.43_{-1.03}^{+1.04}$ & $0.0455_{-0.0008}^{+0.0008}$ & $4.65_{-0.22}^{+0.23}$ & $1424$ & $15$ \\
    5638~b & $2640.767725_{-0.003387}^{+0.002698}$ & $1.003447_{-0.000005}^{+0.000005}$ & $4.00_{-0.17}^{+0.17}$ & $0.57_{-0.22}^{+0.10}$ & $81.90_{-1.70}^{+3.20}$ & $0.0214_{-0.0015}^{+0.0016}$ & $2.56_{-0.23}^{+0.22}$ & $2042$ & $6.0$ \\
    5646~b & $3777.418914_{-0.001611}^{+0.001766}$ & $2.427700_{-0.000009}^{+0.000009}$ & $4.73_{-0.20}^{+0.21}$ & $0.55_{-0.07}^{+0.06}$ & $83.30_{-1.00}^{+1.10}$ & $0.0325_{-0.0009}^{+0.0009}$ & $6.49_{-0.35}^{+0.34}$ & $1992$ & $15$ \\
    5872~b & $3368.027832_{-0.000847}^{+0.000868}$ & $2.242473_{-0.000008}^{+0.000008}$ & $6.48_{-0.27}^{+0.27}$ & $0.68_{-0.04}^{+0.03}$ & $83.95_{-0.57}^{+0.55}$ & $0.0521_{-0.0009}^{+0.0009}$ & $6.67_{-0.32}^{+0.32}$ & $1624$ & $16$ \\
    6349~b & $3641.210145_{-0.001844}^{+0.001737}$ & $2.793480_{-0.000015}^{+0.000015}$ & $8.14_{-0.34}^{+0.29}$ & $0.29_{-0.18}^{+0.14}$ & $88.00_{-1.10}^{+1.30}$ & $0.0429_{-0.0019}^{+0.0019}$ & $5.08_{-0.31}^{+0.33}$ & $1499$ & $11$ \\
    6823~b & $3857.134281_{-0.000817}^{+0.000827}$ & $2.841119_{-0.000004}^{+0.000004}$ & $7.07_{-0.36}^{+0.35}$ & $0.71_{-0.04}^{+0.04}$ & $84.20_{-0.62}^{+0.59}$ & $0.0461_{-0.0013}^{+0.0013}$ & $5.98_{-0.34}^{+0.35}$ & $1468$ & $12$ \\
    6865~b & $3209.781907_{-0.002294}^{+0.002547}$ & $2.446566_{-0.000018}^{+0.000019}$ & $7.44_{-0.60}^{+0.67}$ & $0.68_{-0.08}^{+0.06}$ & $84.80_{-1.00}^{+1.00}$ & $0.0525_{-0.0012}^{+0.0012}$ & $5.02_{-0.46}^{+0.46}$ & $1063$ & $13$ \\
    6968~b & $3317.218829_{-0.000641}^{+0.000638}$ & $2.348197_{-0.000013}^{+0.000013}$ & $6.62_{-0.15}^{+0.11}$ & $0.15_{-0.10}^{+0.12}$ & $88.73_{-1.06}^{+0.88}$ & $0.0422_{-0.0007}^{+0.0007}$ & $5.46_{-0.26}^{+0.26}$ & $1629$ & $12$ \\
    7008~b & $2937.125992_{-0.000826}^{+0.000816}$ & $0.840693_{-0.000001}^{+0.000001}$ & $3.84_{-0.23}^{+0.23}$ & $0.44_{-0.17}^{+0.11}$ & $83.50_{-2.20}^{+2.80}$ & $0.0466_{-0.0010}^{+0.0010}$ & $4.83_{-0.31}^{+0.31}$ & $1864$ & $15$ \\
    7028~b & $3585.609245_{-0.001342}^{+0.001427}$ & $2.459606_{-0.000013}^{+0.000013}$ & $8.00_{-0.28}^{+0.18}$ & $0.18_{-0.12}^{+0.14}$ & $88.71_{-1.11}^{+0.87}$ & $0.0416_{-0.0010}^{+0.0010}$ & $4.15_{-0.25}^{+0.26}$ & $1317$ & $7.2$ \\
    7148~b & $3452.601336_{-0.000795}^{+0.000890}$ & $1.343260_{-0.000013}^{+0.000013}$ & $6.02_{-0.27}^{+0.27}$ & $0.48_{-0.10}^{+0.08}$ & $85.5_{-1.00}^{+1.10}$ & $0.0440_{-0.0012}^{+0.0012}$ & $4.01_{-0.20}^{+0.20}$ & $1514$ & $15$ \\
\hline
\end{tabular}
\label{tab:posterior}
\vspace{0.1cm}
\footnotesize
\begin{flushleft}
\textbf{Notes.}
\tablenotemark{\scriptsize a} Transit mid-time of the first transit in the range of sectors we analyzed.
\tablenotemark{\scriptsize b} Orbital period from the TESS transit fit.
\tablenotemark{\scriptsize c} Inverse-variance weighted mean of the planet-to-star radius ratios in each individual bandpass.
\tablenotemark{\scriptsize d} Equilibrium temperature assuming full day-night heat redistribution and zero albedo (median uncertainty in $T_\mathrm{eq}$ is 2$\%$).
\tablenotemark{\scriptsize e} Emission Spectroscopy Metric (ESM) \citep{Kempton2018}, computed using the maximally hot dayside temperature rather than the scaled full day-night heat redistribution temperature.
\end{flushleft}
\end{table*}

\section{Population-level Analysis}
\label{sec:population_results}

In this section, we combine our newly validated desert dwellers with previously known systems to assemble a sample of 48 planets. We then explore trends in stellar metallicity, kinematic age, and rotational velocity, comparing Neptune desert planets to hot Jupiters and Neptunes on longer-period orbits with the goal of constraining the dominant mechanism responsible for populating the Neptune desert. The full set of samples are available at \dataset[doi:10.5281/zenodo.21142202]{https://doi.org/10.5281/zenodo.21142202}. 

\subsection{Sample Selection}
\label{sec:pop_sample}

We constructed a sample of published desert dwellers using criteria similar to those applied to the planet candidates in Section \ref{sec:candidate_sample}. Using the NASA Exoplanet Archive catalog of confirmed planets \citep[][accessed June 2026]{Akeson2013, Christiansen2025}, we selected known desert dwellers residing within the Neptune desert boundaries of \citet{Castro-Gonzalez2024} orbiting FGK-type stars, further restricting the sample to planets with $2.5~R_\earth < R_p < 8.0~R_\earth$, resulting in 28 known desert dwellers. Although there are additional planets with $R_p > 8.0~R_\earth$ that lie just inside the upper edge of the desert boundary (Figure~\ref{fig:neptunes_sample}), these planets are directly adjacent to the hot Jupiter population in period-radius space. The desert boundaries are empirically defined and have been revised several times \citep[e.g.,][]{Mazeh2016, Castro-Gonzalez2024, Cui2026b}, and the classification of these borderline planets is correspondingly ambiguous as a result. We concluded that the inclusion of planets near the upper boundary of the desert risked contaminating our desert sample with hot Jupiters, making it more difficult to differentiate between the two populations. We therefore decided to omit them from our analysis in order to minimize this risk. The planets in our final sample are shown as red circles in Figure~\ref{fig:neptunes_sample}.

\subsection{Gaia Metallicities}
\label{sec:gaia_data}

We compiled host star metallicities for both our validated sample and known desert dwellers to compare their distributions against those of longer-period Neptune and hot Jupiter hosts. Following \citet{Vissapragada2025}, we constructed comparison samples of hot Jupiters ($100~M_\earth < M_p < 13.6~M_J$, $P < 10$ d), Neptunes in the ridge \citep[$3 \lesssim P \lesssim 6$ d;][]{Castro-Gonzalez2024, Castro-Gonzalez2026}, and Neptunes in the savanna \citep[$P\gtrsim 6$ d;][]{Castro-Gonzalez2024} orbiting FGK-type stars from the same catalog. As in \citet{Vissapragada2025}, we restricted the hot Jupiter sample to host stars with reported planetary mass measurements and fractional $M_p$ or $M_p \sin i$ precisions better than 30\%. 

We adopted Gaia \texttt{GSP-Spec} metallicities, derived from spectra obtained with the Gaia Radial Velocity Spectrometer \citep[$R \sim 11{,}500$;][]{Cropper2018}, rather than compiling literature values from ground-based high-resolution spectra for two reasons. Although the literature values can be more precise than Gaia \texttt{GSP-Spec}, the techniques used to determine metallicity can vary from system to system and metallicity is not uniformly defined, with some works reporting iron abundance ([Fe/H]) and others mean stellar metallicity ([M/H]) instead. Both of these effects could potentially obscure population-level trends. Gaia \texttt{GSP-Spec} instead provides a homogeneous measurement of stellar metallicity across all four comparison samples. Furthermore, because \citet{Vissapragada2025} also drew their metallicities from \texttt{GSP-Spec}, adopting the same source allows us to directly compare with their results and to determine whether the trends they identified persist with larger samples.

\begin{figure*}
    \centering
    \includegraphics[width=0.95\textwidth]{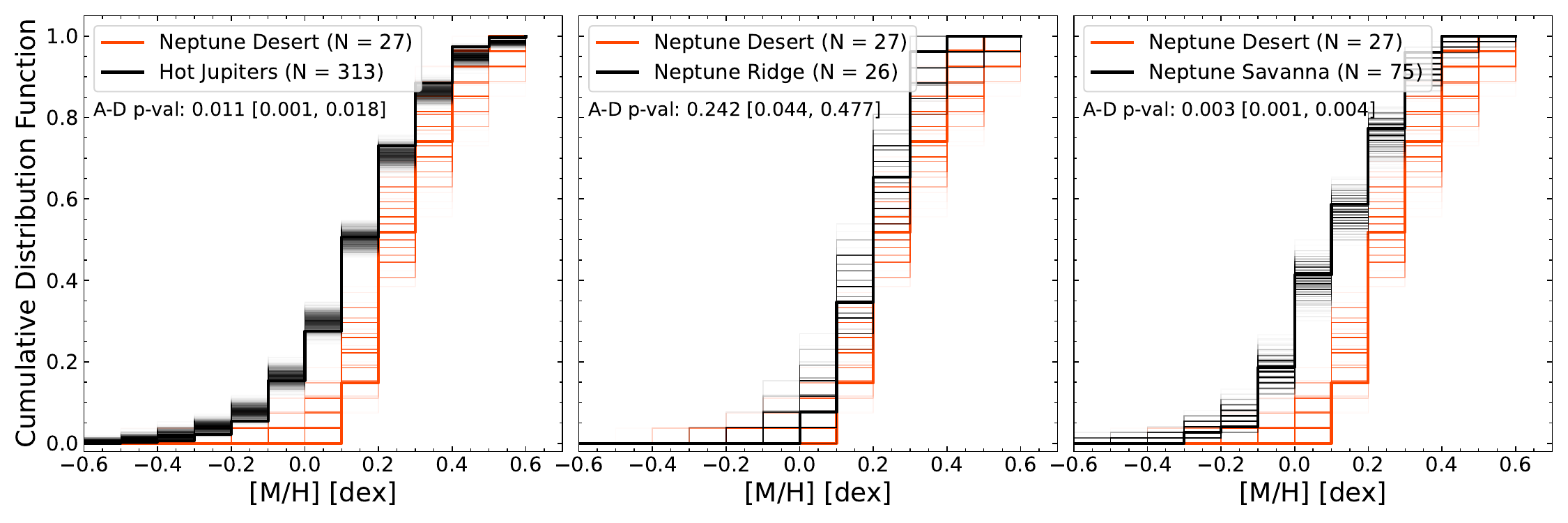}
    \caption{Stellar metallicity cumulative distribution functions (CDFs) of Neptune desert planet hosts compared to hot Jupiter hosts (left), hosts of planets in the Neptune ridge (middle), and hosts of planets in the Neptune savanna (right). All metallicities originate from Gaia \texttt{GSP-Spec}. The dark lines show the observed CDF whereas the lighter-colored lines show CDFs constructed from realizations that propagate measurement uncertainties. The mean AD $p$-values are reported along with their 68$\%$ confidence intervals in brackets.}
    \label{fig:stellar_metallicties}
\end{figure*}

With this motivation in mind, we retrieved the host star metallicities for all four samples (Neptune desert dwellers, hot Jupiters, Neptunes in the ridge, and Neptunes in the savanna) from the \texttt{GSP-Spec} module reported in Gaia DR3 \citep{GaiaCollaboration2023}, accessible via the \texttt{astrophysical\_parameters} table in the Gaia archive. There are \texttt{GSP-Spec} metallicities for 16 of 28 hosts in the published desert sample, 11 of 20 in the newly validated desert sample, 26 of 52 in the Neptune ridge sample, 75 of 136 in the savanna sample, and 313 of 484 in the hot Jupiter sample. Finally, we applied the polynomial metallicity correction of the \citet{Yee2023} and calibrated $\log g$ values using the relation of \citet{Recio-Blanco2023}. Unlike \citet{Vissapragada2025}, we include host stars with metallicity uncertainties larger than 0.1 dex to maximize the sample size of each group. Like \citet{Vissapragada2025}, we propagated measurement uncertainties by drawing each metallicity value from a Gaussian centered on the measured value with a width equal to its uncertainty, constructing the cumulative distribution function (CDF) of each population from those draws and repeating this process 1000 times. For each of the 1000 realizations, we performed an Anderson-Darling (AD) test on the two resampled populations to determine whether they are consistent with being drawn from the same underlying metallicity distribution. In Figure~\ref{fig:stellar_metallicties}, we present the metallicity CDFs of each population and report the mean AD $p$-value along with the 68$\%$ confidence interval across the realizations. The results show that Neptune desert host stars are more metal-rich than hot Jupiter hosts and Neptune savanna hosts (AD $p$-value $<$ 0.05). However, at current sample sizes of the Neptune desert and the Neptune ridge, the two distributions are statistically indistinguishable (AD $p$-value $>$ 0.05). This null result may reflect a genuine similarity between the desert and ridge metallicity distributions, or it may be a byproduct of the \texttt{GSP-Spec} precision. A more precise and homogeneous stellar metallicity source for these two populations, analogous to the California Kepler Survey \citep{Petigura2017, Johnson2017}, or larger samples could potentially help distinguish these between possibilities.

\subsection{Galactic Kinematics}
\label{sec:kinematics}

We compared the Galactic kinematics of Neptune desert planet host stars to those of field stars, extending the work of \citet{Hallatt2026} to a larger sample. Older stellar populations exhibit larger velocity dispersions through gravitational interactions with the Galactic disk -- the age-velocity dispersion relation \citep[AVR; e.g.,][]{Wielen1977, Binney2000} -- making kinematics a useful probe of the typical ages of planet host star populations. Previously, \citet{Hamer2019} showed that hot Jupiter host stars have a lower velocity dispersion than field stars, indicating that hot Jupiter hosts are younger than field stars. \citet{Hallatt2026} extended this comparison to Neptune desert planet hosts, finding a velocity dispersion of 37.5~km~s$^{-1}$ that is consistent with that of the matched field star sample ($44.0 \pm 4.6$~km~s$^{-1}$). However, the small number of known Neptune desert planets produces a correspondingly small matched field star sample. The resulting field star velocity dispersion distribution is broad enough to be consistent with the velocity dispersion of hot Jupiter hosts \citep[$\approx$ 36~km~s$^{-1}$;][]{Hamer2019} as well, motivating a larger sample.

We followed the kinematic comparison methodology of \citet{Hallatt2026}, which we briefly summarize here. We adopted the same field star sample of $10^7$ Gaia DR3 stars with six-dimensional astrometric solutions satisfying the quality cuts of \citet{Hamer2019}, excluding evolved stars that lie one absolute G band magnitude above the Pleiades main sequence (see Figure 1 of \citealt{Hamer2019}). Applying the same requirements to desert dweller hosts, three stars (K2-45, Kepler-1520, and Kepler-656) lack Gaia DR3 RVs and are excluded from the kinematic analysis, while three others (TOI-6349, TOI-5646, and TOI-2688) lie just beyond the evolved-star boundary, but are retained, yielded a final sample of 45 stars. Although field stars beyond this limit are excluded by the quality cuts, these three hosts lie sufficiently close to the limit that well-matched field stars remain available in the $z_{\rm max}$ and color matching step. 

We computed Galactic UVW velocities using \texttt{Astropy} \citep{AstropyCollaboration2022} and estimated oscillation amplitudes $z_{\rm max}$ for both desert dweller hosts and field stars. We then constructed $10^4$ Monte Carlo ensembles of field stars matched to the $z_{\rm max}$ and color distributions of the desert dweller host stars following \citet{Hallatt2026}, and computed the velocity dispersion $\sigma_{UVW}$ of each ensemble, where $\sigma_{UVW} = N_\star^{-1} \Sigma_i \left[ \left(U_i - \langle U \rangle\right)^2 + \left(V_i - \langle V \rangle\right)^2 + \left(W_i - \langle W \rangle\right)^2 \right]^{1/2}$, $N_\star$ is the sample size ($N_\star = 45$ for the desert dweller hosts), and $\langle U \rangle$, $\langle V \rangle$, and $\langle W \rangle$ are the mean velocity components of the sample. 

\begin{figure}
    \centering
    \includegraphics[width=0.95\columnwidth]{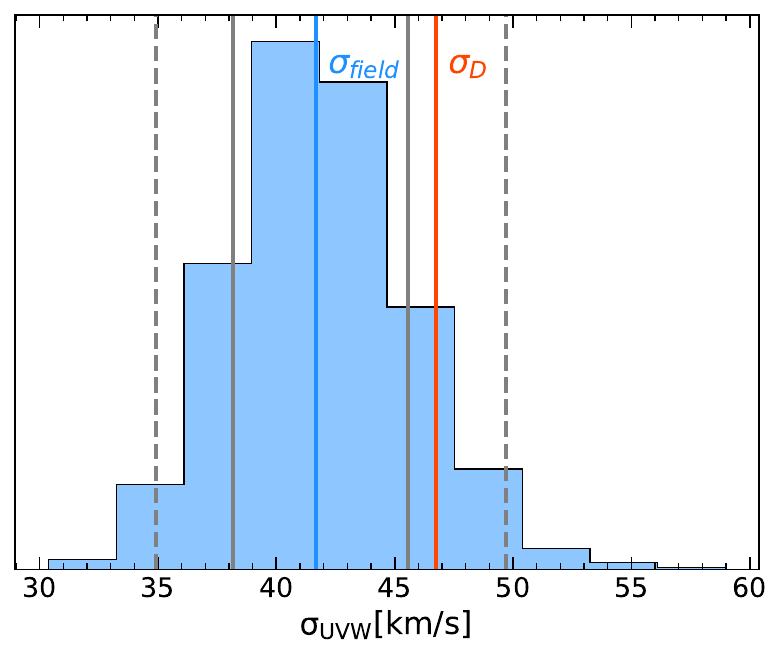}
    \caption{Galactic velocity dispersion of Neptune desert planet host stars compared to matched field star samples. The blue histogram shows the distribution of velocity dispersions measured from Monte Carlo ensembles. The solid blue line marks the median velocity dispersion of the field star distribution ($\sigma_\mathrm{field}$) while the solid red line marks the velocity dispersion of Neptune desert planet hosts ($\sigma_\mathrm{D})$. Solid and dashed grey lines indicate the 68$\%$ and 95$\%$ confidence intervals of the field star distribution, respectively.}
    \label{fig:kinematics}
\end{figure}

As shown in Figure~\ref{fig:kinematics}, we find that the velocity dispersion of desert dweller hosts is 46.76~km~s$^{-1}$. This velocity dispersion is $\approx10$~km~s$^{-1}$ higher than hot Jupiter hosts and slightly higher than that of the matched field stars ($41.69 \pm 3.76$~km~s$^{-1}$), but the difference between field stars and desert dweller hosts is only $1.3\sigma$. Our velocity dispersion is also $\approx$ 9~km~s$^{-1}$ higher than that found by \citet{Hallatt2026} for Neptune desert host stars. This gap stems from the different desert definitions used in each study. We adopted the \citet{Castro-Gonzalez2024} boundaries in radius--period space (Section~\ref{sec:pop_sample}), whereas \citet{Hallatt2026} defined the desert as a box in mass--period space. As a result, our sample excludes nine systems from the \citet{Hallatt2026} sample that lie outside the \citet{Castro-Gonzalez2024} boundaries in radius--period space, and our sample includes 8 published planets that lie inside this boundary but lack mass measurements. When we apply our methodology to the \citet{Hallatt2026} sample, we independently recover their velocity dispersion of 37.5~km~s$^{-1}$. The 25 published systems in our sample have a velocity dispersion of 46.46~km~s$^{-1}$, consistent with the 46.76~km~s$^{-1}$ of the full sample, indicating that the newly validated planets do not drive this difference. 

\subsection{Stellar Rotational Velocity as a Function of Age}
\label{sec:spin}

\begin{figure*}
    \centering
    \includegraphics[width=0.95\textwidth]{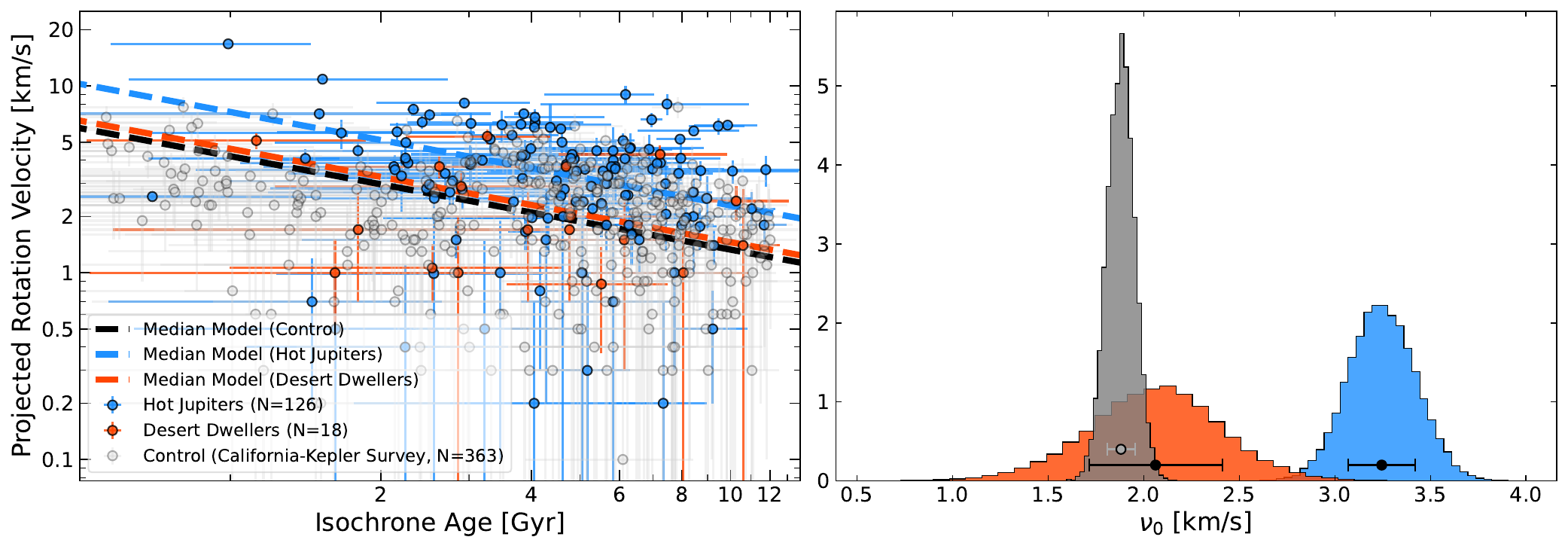}
    \caption{\textit{Left:} Projected rotational velocity as a function of isochrone age for G-type stars hosting Neptune desert planets (red), transiting hot Jupiters (blue), and small transiting planets ($R_p < 4~R_\earth$) observed by the California-Kepler Survey (gray). The dashed lines correspond to the median spin-down model for each stellar population. \textit{Right:} The posterior distribution of the typical $v \sin i$ at 5 Gyr ($v_0$) for each population.}
    \label{fig:tidal_spin}
\end{figure*}

\citet{TejadaArevalo2021} previously showed that Sun-like stars hosting hot Jupiters spin faster than (i) Sun-like stars hosting small planets on similarly close-in orbits and (ii) Sun-like stars hosting Jovian-mass planets on more distant orbits. This excess rotation has been attributed to tidal interactions between hot Jupiters and their host stars. As \citet{TejadaArevalo2021} explain, hot Jupiters are massive and close-in enough to raise tides on their host stars, which generate a torque that transfers angular momentum from the planet's orbit to the star. As a result of angular momentum conservation, this process shrinks the orbit of the hot Jupiter (i.e., tidal decay) and spins up the host star (i.e., tidal spin-up). Less massive or more distant planets raise weaker tides and are thus less affected. Here, we examine the projected rotational velocities ($v \sin i$) of desert dweller host stars as a function of isochrone age, testing whether they show evidence of tidal spin-up. This is predicted by \citet{Hallatt2026} in the scenario in which desert dwellers descend from hot Jupiters that tidally decay and experience Roche lobe overflow.

All of the desert dwellers in our sample are transiting, so we restricted our comparison samples of hot Jupiters and small planets to transiting systems to avoid complications in comparing $v \sin i$ between groups consisting of transiting and Doppler-detected systems \citep{TejadaArevalo2021}. We further restricted the samples to G-type stars (5200 K $< T_{\rm eff} <$ 6000 K) as K stars generally rotate too slowly to resolve small differences in $v \sin i$ and there are relatively few desert dwellers orbiting F stars. 

The control sample (N = 363) consists of G-type stars hosting small transiting planets ($R_p < 4~R_\earth$) observed by the California Kepler Survey \citep[CKS;][]{Petigura2017, Johnson2017}, from which we adopted spectroscopic $T_{\rm 
eff}$, $\log g$, metallicity, and $v \sin i$ measured from Keck/HIRES. The hot Jupiter sample (N = 126) follows the same mass criteria as in Section \ref{sec:gaia_data} with the additional requirement that systems have reported $v \sin i$ on the NASA Exoplanet Archive \citep{Akeson2013, Christiansen2025}, from which we also collected spectroscopic $T_{\rm eff}$, $\log g$, metallicity, and $v \sin i$. The desert dweller sample (N = 18) combines known and validated planets around G-type stars. The spectroscopic parameters of the known planets were drawn from the NASA Exoplanet Archive and supplemented, where necessary, with publicly available data from the ExoFOP website\textsuperscript{\ref{fn:exofop}} and the California Kepler Survey. For all three samples, we computed isochrone ages using \texttt{isoclassify} as described in Section \ref{sec:isoclassify}

After constructing our three samples with measured $v \sin i$ and isochrone ages, we fitted a spin-down relation \citep{Skumanich1972} to each population following \citet{TejadaArevalo2021},

\begin{equation}
    v \sin i = v_0 \left( \frac{\rm{age}}{5~\rm{Gyr}} \right )^{-1/2},
\end{equation}
where $v_0$ is the only free parameter, representing the typical $v \sin i$ at 5 Gyr. Since both variables, $v \sin i$ and isochrone age, have uncertainties -- often asymmetric in the case of isochrone age -- we fitted this model using a hierarchical Bayesian model (HBM). A HBM is well-suited to pool information across a sample to infer population-level parameters while propagating all sources of uncertainty through the fit \citep[see e.g.,][]{Giacalone2026}. 

In this framework, the observed parameter is the projected rotational velocity $(v \sin i)_o$ of each star. The latent parameters are the true projected rotational velocity $(v \sin i)_t$ and the true stellar age, for which we adopted the posterior distributions from \texttt{isoclassify} as priors. The true velocity is related to the observed velocity through 

\begin{equation}
    (v \sin i)_o \sim \mathcal{N}\left((v \sin i)_t, \sqrt{\sigma^2_{(v \sin i)_o} 
    + S^2}\right),
\end{equation}
where $\sigma_{(v \sin i)_o}$ is the measurement uncertainty on $(v \sin i)_o$. For stars with only an upper limit on $(v \sin i)_o$, we approximated the measurement as a Gaussian by setting both the central value and the $1\sigma$ uncertainty to half the upper limit (e.g., an upper limit of 2~km~s$^{-1}$ becomes $1.0 \pm 1.0$~km~s$^{-1}$). $S$ is the intrinsic scatter in the $v \sin i$--age relation. The true velocity is itself drawn from the spin-down relation,

\begin{equation}
    (v \sin i)_t \sim \mathcal{N}\left(v_0 \left(\frac{\rm{age}}{5 \, 
    \rm{Gyr}}\right)^{-1/2}, S\right).
\end{equation}

The hyperparameters of the model are $v_0$ and $S$. We adopt a uniform prior $v_0 \sim \mathcal{U}(0, 50)$ km s$^{-1}$ and a log-uniform prior $\log S \sim \mathcal{U}(-5, 1)$. We used \texttt{PMC3} \citep{Salvatier2015} to sample the posterior distribution of our model parameters via Markov Chain Monte Carlo (MCMC). In our fits, we ran 4 chains for 10,000 draws each with 5,000 tuning steps. As with our light curve model, we ensured convergence using the Gelman-Rubin statistic. As shown in Figure~\ref{fig:tidal_spin}, for the control sample we find $v_0 = 1.88 \pm 0.07$~km~s$^{-1}$, for hot Jupiters (HJ) we find $v_0=3.24 \pm 0.18$~km~s$^{-1}$, and for desert dwellers (DD) we find $v_0 = 2.06 \pm 0.35$~km~s$^{-1}$.  The desert dweller hosts exhibit a rotational velocity distribution that is consistent with the control sample at $1\sigma$, but inconsistent with the hot Jupiter population at $3\sigma$. The significance is computed as $\left| \Delta v_0 \right| / \sqrt{\sigma_{\mathrm{HJ}}^2 + \sigma_{\mathrm{DD}}^2}$, with $\Delta v_0$ the difference between the nominal values of $v_0$ for the two populations and $\sigma_{\mathrm{HJ}}$ and $\sigma_{\mathrm{DD}}$ their respective uncertainties. We note that because $v_0$ represents the typical $v\sin i$ at 5 Gyr, differences in $v_0$ between groups could partially reflect differences in the underlying obliquity ($i$) distributions rather than differences in rotation rate alone. Sun-like stars hosting hot Jupiters show observational evidence of low obliquities \citep[e.g.,][]{Winn2010, Albrecht2012} and there is some statistical evidence that Sun-like stars in the Kepler sample also have low obliquities \citep[e.g.,][]{Mazeh2015, Winn2017}. The obliquity distribution of Sun-like stars hosting Neptune desert planets remains poorly constrained and is one important reason for prioritizing such measurements for these systems.

\section{Discussion}
\label{sec:summary}

In this section, we discuss the implications of these findings for the proposed hypotheses for the origin of planets located in the Neptune desert.

\subsection{Tidal Inspiral of Hot Jupiters}

Several studies \citep[see e.g.,][]{Valsecchi2015, Valsecchi2014, Jackson2016, Hallatt2026} have proposed that the desert may be populated by the tidal inspiral of hot Jupiters. In this scenario, the orbits of hot Jupiters tidally decay over billions of years until the planets undergo catastrophic Roche lobe overflow. This creates massive outflows that exert a torque on the remnant planetary cores, causing them to migrate outward onto long-term stable orbits. 

This model predicts that stars hosting planets in the desert should be metal-rich, just like hot Jupiter hosts. 
\citet{Vissapragada2025} previously found that the host star metallicity distribution for planets in the desert ($N=15$) was indistinguishable from that of hot Jupiter hosts. However, with our larger sample ($N=27$), we find that Neptune desert planet hosts are statistically more metal-rich than hot Jupiter hosts, which is somewhat in tension with this prediction. We discuss a possible solution to this problem in Section~\ref{sec:metallicity_disc}.

Since tidal decay operates on Gyr timescales, this scenario also predicts that stars hosting planets in the desert should be systematically older than hot Jupiter hosts \citep{Valsecchi2014, Valsecchi2015}. \cite{Hamer2019} previously found that hot Jupiters exhibit a lower Galactic velocity dispersion than comparable field stars, and concluded that tidal inspiral must destroy hot Jupiters while their host stars are still on the main sequence. We therefore expect qualitatively that the Galactic velocity dispersion of stars hosting planets in the Neptune desert should be shifted away from hot Jupiter hosts and toward the direction of field stars, though this scenario makes no quantitative prediction for exactly how the two dispersions should compare. \citet{Hallatt2026} previously found that stars hosting planets in the desert ($N=22$) have a velocity dispersion of 37.5~km~s$^{-1}$, lower than that of their matched field star sample ($44.0 \pm 4.6$~km~s$^{-1}$), albeit still consistent at the $<2\sigma$ level. As shown in Figure~\ref{fig:kinematics}, our expanded Neptune desert sample ($N=45$)\footnote{Our sample excludes 9 stars from the sample of \citet{Hallatt2026} due to differences in the adopted Neptune desert boundaries; see Section~\ref{sec:kinematics}.} yields a dispersion of 46.8~km~s$^{-1}$, slightly above that of field stars ($41.7 \pm 3.8$~km~s$^{-1}$), with the difference remaining insignificant at $1.3\sigma$. While this is qualitatively consistent with the expectations for this scenario, further work is needed to determine how a post-tidal-inspiral population would be expected to compare to the velocity dispersion of field stars and whether our current sample is already large enough to detect that difference.  

Lastly, this scenario also makes a prediction about the rotation rates of the host stars. As described in Section~\ref{sec:spin}, tidal torques between a hot Jupiter and its host star transfer angular momentum from the planet's orbit to the star, driving both tidal decay and tidal spin-up. \citet{Hallatt2026} showed that if the hot Jupiter subsequently undergoes Roche lobe overflow during tidal inspiral, the escaping outflow also transfers angular momentum to the star, further spinning it up. They calculated that this tidal spin-up signature should persist for a $\sim$Gyr after the remnant core of the hot Jupiter reaches its final orbital semi-major axis, predicting that Neptune desert planet hosts should exhibit elevated spin rates larger than or comparable to those of hot Jupiter hosts. However, we find that the projected rotational velocity distribution of G stars hosting planets in the desert (see Figure~\ref{fig:tidal_spin}) is consistent with that of stars hosting small transiting planets ($R_p < 4~R_\earth$) at $1\sigma$ and inconsistent with that of hot Jupiter hosts at $3\sigma$ (subject to some uncertainty from spin-orbit geometries; see Section~\ref{sec:spin}). 

Although \citet{Hallatt2026b} noted that tidal spin-up may be suppressed in systems that begin in strongly retrograde configurations, these configurations are expected to be rare. Surveys of hot Jupiter obliquities indicate that most hot Jupiters orbiting G stars have orbits that are well aligned with their host star's spin axis \citep[e.g.,][]{Knudstrup2024}. Thus, our result instead indicates that these stars were either never spun up to begin with, or that any spin-up occurred relatively early in the histories of these systems and was subsequently erased by magnetic braking over Gyr timescales. We conclude that although the kinematic ages of Neptune desert planet hosts are broadly consistent with the tidal inspiral scenario, the elevated host star metallicities and absence of tidal spin-up somewhat disfavor this hypothesis. In the future, measurements of the obliquity distribution of planets located in the Neptune desert will provide a complementary test of this model \citep{Hallatt2026b}.

\subsection{High-Eccentricity Migration of Jovian-mass Progenitors}

High-eccentricity migration of Jovian-mass progenitors has also been proposed as a mechanism for populating the Neptune desert. In this scenario, a gas giant planet with a large initial orbital semi-major axis is perturbed onto a highly eccentric orbit by dynamical interactions with one or more massive outer companions. Tidal dissipation during close pericenter passages then gradually circularizes the planet onto a close-in orbit \citep[e.g.,][]{Faber2005, Guillochon2011, Owen2018, Yu2024, Petrovich2026, Fan2026, Zanazzi2026}. If the planet's initial pericenter is located close to the Roche limit, these passages can strip the outer gaseous envelope, leaving behind a dense remnant core on a stable circular orbit \citep{Weldon2026, Zanazzi2026}

Like the tidal inspiral scenario, this model also makes specific predictions for the metallicites, ages, and spin rates of stars hosting planets located in the Neptune desert. First, since the progenitors of desert-dwelling planets are proto-hot Jupiters undergoing high-eccentricity migration, their host stars should also be drawn from the same parent population as hot Jupiter hosts. Our finding that planets in the desert have elevated host star metallicities relative to hot Jupiters (see Figure~\ref{fig:stellar_metallicties}) is therefore somewhat in tension with this prediction, just as it was for the tidal inspiral model (however, see \S\ref{sec:metallicity_disc} for a possible solution). This also assumes that most hot Jupiters formed via high-eccentricity migration \citep[see e.g.,][]{Hallatt2020, Yee2023}; if this population is a minority of all hot Jupiters \citep[e.g.,][]{Bailey2018}, then it may be inaccurate to use the full hot Jupiter sample to characterize its host star metallicity distribution. 

High-eccentricity migration can occur at any point during a system's lifetime, and the predicted tidal inspiral timescales of planets located in the desert are much longer than those of hot Jupiters. As a result, this scenario predicts that stars hosting planets in the desert should span a broad range of ages. This is distinct from the tidal inspiral model, which predicts that planets in the desert preferentially orbit older stars. Our finding (see Figure~\ref{fig:kinematics}) that the Galactic kinematics of Neptune desert planet hosts are statistically indistinguishable from that of a matched sample of field stars ($1.3\sigma$) is therefore in good quantitative agreement with predictions from the high-eccentricity migration model. The substantial intrinsic scatter of the age-velocity dispersion relation \citep[e.g.,][]{Holmberg2009} indicates that even a matched sample of field stars should span a broad range of ages.

Lastly, unlike the tidal inspiral scenario, the high-eccentricity migration scenario predicts that stars hosting planets in the desert should not be tidally spun up at the present day. In this scenario, any tidal spin-up must occur during the high-eccentricity migration phase while the progenitor planets are most massive, as the relatively low-mass remnant planets in the desert are generally too small and distant at their present orbits to tidally spin up their host stars. We therefore expect that only the subset of systems that recently underwent high-eccentricity migration could potentially exhibit signs of tidal spin-up. Our finding (Figure~\ref{fig:tidal_spin}) that the G-type host stars of Neptune desert planets show no evidence for widespread tidal spin-up is in agreement with this hypothesis. Although the elevated host star metallicities present a challenge for this scenario, we conclude that our measured Galactic kinematics and the absence of tidal spin-up are broadly consistent with high-eccentricity migration as a formation channel for Neptune desert planets. 

\subsection{A Possible Explanation for the Enhanced Metallicities of Desert Dweller Host Stars}
\label{sec:metallicity_disc}

\begin{figure}
    \centering
    \includegraphics[width=0.95\columnwidth]{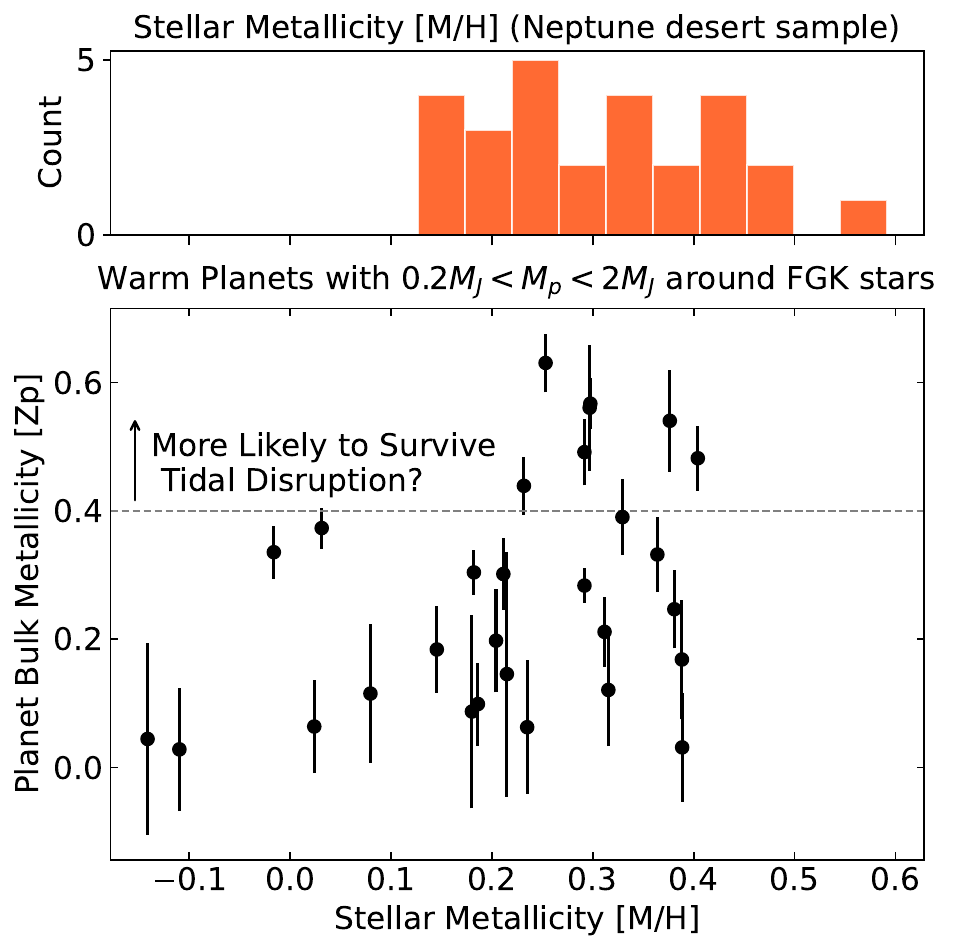}
    \caption{\textit{Top:} Stellar metallicity distribution ([M/H]) of Neptune desert planet host stars from Gaia \texttt{GSP-Spec}. \textit{Bottom:} Planet bulk metallicity \citep{Chachan2025} as a function of stellar metallicity from Gaia \texttt{GSP-Spec} for warm planets ($T_\mathrm{eq}< 1000$~K) with masses $0.2~M_J <M_P<2~M_J$ orbiting FGK-type stars. The dashed grey line marks $Z_P = 0.4$. Planets with $Z_P$ higher than this threshold are only found around the most metal-rich stars  ([M/H]$ > 0.2$; see Section~\ref{sec:metallicity_disc} for a discussion of the potential implications).}
    \label{fig:bulk_metallicity}
\end{figure}

The elevated metallicities of stars hosting planets in the desert pose a challenge for both the tidal inspiral and high-eccentricity migration scenarios. However, this might naturally be explained if only a subset of the Jovian-mass progenitors in each scenario survive tidal disruption. We speculate that more metal-rich host stars may preferentially form gas giant planets with more massive cores, which could in turn help planets survive tidal disruption. We consider whether or not there is any potential evidence for this hypothesis using bulk metallicity measurements for warm ($T_\mathrm{eq}<1000$~K) Jovian-mass planets from \cite{Chachan2025}. We obtain Gaia metallicities for the host stars in this sample following the same approach as in \S\ref{sec:gaia_data}, and plot planet bulk metallicity as a function of stellar metallicity in Figure~\ref{fig:bulk_metallicity}. We find that this figure tentatively supports our hypothesis, although the current sample size is too small to draw any definitive conclusions. This comparison also assumes that warm Jupiters have a similar core-mass distribution to hot Jupiters. Some warm Jupiters likely migrated quiescently or formed in-situ \citep[e.g.,][]{Huang2016, Wu2023}, and may therefore have formed in a different region of the protoplanetary disk than the Jovian-mass progenitors of Neptune desert planets. Although it would be preferable to compare directly to the hot Jupiter population, their radii are inflated by a mechanism that remains poorly understood. Since interior models cannot reliably account for this inflation, \cite{Chachan2025} excluded planets with $T_\mathrm{eq}>1000$~K from their bulk metallicity estimates. Warm Jupiters are therefore the best available comparison sample. If our hypothesis is correct, the observed metallicity offset may reflect a survival bias, where desert planets are preferentially drawn from the metal-rich tail of the hot Jupiter host star distribution. 

\subsection{Occurrence Rate of Planets in the Neptune Desert}

If only a subset of hot Jupiters survive tidal disruption to populate the Neptune desert, then the relative occurrence rates of desert dwellers versus hot Jupiters can be used to constrain the efficiency of this process. \citet{Cui2026} recently presented a first estimate of the occurrence rate for Neptune desert planets around FGK-type stars using a sample of unconfirmed candidates identified over four years of TESS full-frame image data. They reported a value of $0.08 \pm 0.01\%$, implying that the occurrence rate of planets in the desert is approximately a factor of $5-7$ lower than the occurrence rate of hot Jupiters \citep[e.g.,][]{Fressin2013, Petigura2018, Beleznay2022}. Although this study used various quality checks to remove as many false positives as possible, this number may still be an over-estimate given the high rate of false positives in this region \citep{Magliano2023a}. The only way to eliminate this potential bias is to complete the census of genuine Neptune desert planets in the TESS candidate catalog by obtaining final dispositions for \emph{all} candidates located in the desert. 

In this work, we take a significant step toward this goal by statistically validating 20 Neptune desert planets, nearly doubling the existing population. However, the population is likely incomplete: several genuine Neptune desert planets probably remain in the TESS planet candidate catalog. In our vetting analysis, we identified 10 additional candidates (TOI-1546, TOI-1869, TOI-2539, TOI-2684, TOI-2996, TOI-3268, TOI-3299, TOI-3433, TOI-4366, and TOI-7303) with a false positive probability (FPP)$<0.5$ and a nearby false positive probability (NFPP) $>0.1$ that are not included in our validated sample. These candidates generally exhibit U-shaped transit signals, typical of transiting planets, but the origin of the transit signals remains uncertain. These targets are generally faint enough that one or more nearby stars within the TESS aperture could host the transit signal instead of the target star. Nonetheless, we consider this region of FPP and NFPP space to harbor the bulk of the remaining genuine planets in the TESS catalog, since their disposition is limited by insufficient follow-up. Ground-based follow-up observations, including high-resolution imaging and multi-color transit light curves, will be critical for establishing the planetary nature of these candidates. 

Beyond this set, additional genuine planets may remain among candidates with higher FPP or NFPP, but we expect their fraction to decline as FPP and NFPP increase. Candidates with higher FPP tend to exhibit more V-shaped (as opposed to U-shaped) transits, which are more characteristic of false positives like eclipsing binaries than of transiting planets, since grazing planetary transits are comparatively rare \citep[e.g.,][]{Kipping2016}. Similarly, higher NFPP reflects a greater likelihood that a nearby star, rather than the target, hosts the signal, making a genuine Neptune desert planet less probable. Overall, the validation of any subset of these unconfirmed candidates would represent another meaningful addition to the sample of known Neptune desert planets, further improving the sensitivity of population-level demographic studies. Additional follow-up of these candidates would also reduce the risk of bias in occurrence rate studies by eliminating false positives and increasing confidence in the remaining planet candidate sample.

\section{Conclusions}\label{sec:conclusions}

In this study, we nearly doubled the existing population of known Neptune desert planets and explored population-level trends. We accomplished this by systematically vetting a sample of 103 TESS planet candidates located in the Neptune desert with FGK host stars. Using complementary data from both ground- and space-based telescopes, we statistically validated 20 new transiting planets spanning a period range of $0.8-2.9$ days and a radius range of $2.6-7.8\,R_\earth$. These systems are all single-transiting, with no additional transiting companions detected by TESS to date. The host stars in our sample are largely isolated, with no nearby stellar companions aside from one system with a faint, wide companion. This likely reflects a bias introduced by our decision to only consider candidates with nearby false positive probabilities less than 0.1 prior to the inclusion of ground-based transit observations.

We combined our sample of newly validated planets with the known population of Neptune desert planets to characterize their host star metallicites, kinematic ages, and rotational velocities. Our analysis revealed three distinct trends in the properties of stars hosting planets in the desert: 

\begin{enumerate}
    \item The host stars of Neptune desert planets are statistically \textit{more} metal-rich than those hosting either hot Jupiters or planets in the Neptune savanna (Figure~\ref{fig:stellar_metallicties}). The stellar metallicity distributions of Neptune desert planets and planets in the Neptune ridge are statistically indistinguishable, although we caution that the sensitivity of this comparison is limited by the current sample sizes.
    \item The host stars of Neptune desert planets exhibit Galactic kinematics consistent with a matched sample of field stars (Figure~\ref{fig:kinematics}). The velocity dispersion of desert dweller hosts is slightly higher than that of the field star sample, but consistent at $<2\sigma$. This implies that stars hosting planets in the desert span a broad range of ages, unlike the sample of hot Jupiter hosts.
\item G-type stars hosting planets in the Neptune desert show no evidence for tidal spin-up after accounting for age effects, in contrast to the hot Jupiter population (Figure~\ref{fig:tidal_spin}). Their projected rotational velocity distribution is consistent with that of G-type stars hosting small transiting planets ($R_p < 4~R_\earth$) at $1\sigma$ and inconsistent with that of hot Jupiter hosts at $3\sigma$.
\end{enumerate}

These three observational results together appear to be most naturally explained by high-eccentricity migration as the dominant formation channel for Neptune desert planets, although they do not necessarily rule-out tidal inspiral as a viable mechanism. The absence of tidal spin-up and the broad kinematic age distribution, including the presence of old host stars that are largely absent from the hot Jupiter population \citep[e.g.,][]{Bryant2025}, are both naturally explained by this scenario. We additionally speculate that the enhanced metallicities of stars hosting planets in the desert might reflect a survival bias where gas giants with more massive cores are more likely to survive tidal disruption (Figure~\ref{fig:bulk_metallicity}). Alternatively, if only a subset of hot Jupiters formed via high-eccentricity migration, we may not have an accurate understanding of the host star metallicities of the progenitor population.

Our expanded sample of planets in the desert can also be used to carry out other complementary tests of the tidal inspiral and high-eccentricity migration models. High-eccentricity migration tends to produce a broad distribution of spin-orbit misalignments, in contrast to the tidal inspiral scenario, which predicts spin-orbit alignment due to angular momentum transfer during Roche lobe overflow \citep{Hallatt2026b}. Obliquity measurements of Neptune-sized planets \citep[e.g.,][]{Bourrier2025, Espinoza-Retamal2026} in the desert therefore offer another direct observational test to further distinguish between these two channels. 

The high-eccentricity migration model also predicts that planets located in the desert should rarely have nearby planetary companions, as high-eccentricity migration of a Jovian progenitor would likely destabilize the orbits of nearby planets \citep{Liveoak2026}. Consistent with this picture, \cite{Thomas2026} recently found that Neptune desert hosts have nearby companions ($P <$ 200 d) at a significantly lower rate than savanna hosts. However, the massive outer companions that originally drove this migration could be detectable via long-baseline radial velocity surveys \citep[e.g.,][]{Zink2023} or via astrometry from the upcoming Gaia DR4 \citep[see e.g.,][]{Lammers2026}. Systematic radial velocity follow up and/or Gaia DR4 astrometry of desert dwellers offers a direct test of this prediction, constraining the architecture of these systems and the nature of the perturbing bodies. 

High-eccentricity migration naturally predicts a continuum of outcomes depending on the pericenter distance and core mass of the progenitor. Some planets survive as intact hot Jupiters, some are partially stripped into a Neptune desert planet, and some are completely disrupted. Mass measurements of transiting planets located in the desert can be used to constrain their core mass fractions and corresponding mass loss histories. If planets in the desert have Uranus-like tidal quality factors \citep[$Q' = 1.1-3.9\times10^5$;][]{TITTEMORE1989}, it is also possible that the subset near the outer edge of the desert may not yet have fully circularized \citep[e.g.,][]{YODER1981, Puranam2018}. Future population-level models should also be able to reproduce the relative occurrence rates of hot Jupiters and Neptune desert planets, as well as the period-dependent density distribution of planets located in the desert. 

If these studies can definitively demonstrate that planets in the desert are the stripped cores of Jovian-mass progenitors, they have the potential to provide us with an unprecedented window into the internal structures and compositions of giant planet cores outside of the Solar System. However, it is currently unclear whether the tidal stripping process would destroy any primordial metallicity gradients via enhanced convective mixing. This question is likely answerable using existing models for the internal structure and long-term evolution of young gas giant planets \citep[e.g.,][]{Knierim2025, Helled2025, Sur2026, Chen2026, TejadaArevalo2026}. 

\section*{Acknowledgments}

We thank the referee for a helpful report. We also thank Tim Hallatt, Yayaati Chachan, and Joshua Winn for helpful conversations. We would like to thank the Palomar Observatory staff and telescope operators, including Kathleen Koviak and Diana Roderic for their assistance with the observations of TOI-6349. This work is based on observations obtained at the Hale Telescope, Palomar Observatory, as part of a collaborative agreement between the Caltech Optical Observatories and the Jet Propulsion Laboratory (operated by Caltech for NASA). This research has been partially supported by the NASA United States Contributions to the Ariel Preparatory Science Program (USCAPS) under grant numbers NASA-80NSSC25K0186 and NASA-80NSSC25K0181. The research has been done as part of the NASA Ariel Science Center (NASC) managed by JPL for NASA and operated at Caltech/IPAC in support of NASA's participation in the ESA mission Ariel. This research has made use of the Exoplanet Follow-up Observation Program \citep{exofop5} website, which is operated by the California Institute of Technology, under contract with the National Aeronautics and Space Administration under the Exoplanet Exploration Program.

DRC acknowledges partial support from NASA Grant 18-2XRP18\_2-0007. 

Some of the observations in this paper made use of the High-Resolution Imaging instruments ‘Alopeke and Zorro were obtained under Gemini Proposal Numbers: GN-2025A-Q-218, GN-2024B-Q-307, GS-2025B-Q-213, GS-2024B-Q-312. ‘Alopeke and Zorro were funded by the NASA Exoplanet Exploration Program and built at the NASA Ames Research Center by Steve B. Howell, Nic Scott, Elliott P. Horch, and Emmett Quigley. The instruments are mounted on the Gemini North and South telescopes of the international Gemini Observatory, a program of NSF’s OIR Lab, which is managed by the Association of Universities for Research in Astronomy (AURA) under a cooperative agreement with the National Science Foundation. on behalf of the Gemini partnership: the National Science Foundation (United States), National Research Council (Canada), Agencia Nacional de Investigación y Desarrollo (Chile), Ministerio de Ciencia, Tecnología e Innovación (Argentina), Ministério da Ciência, Tecnologia, Inovações e Comunicações (Brazil), and Korea Astronomy and Space Science Institute (Republic of Korea).

This article is based on observations made with the MuSCAT2 instrument, developed by ABC, at Telescopio Carlos Sánchez operated on the island of Tenerife by the IAC in the Spanish Observatorio del Teide. This work is partly supported by JSPS KAKENHI Grant Numbers JP24H00017, JP25K24620, JP26H01402, JP26K00755, JP26K17193, JP24K00689, JP24K17082 and JP24H00248.

We acknowledge financial support from the Agencia Estatal de Investigaci\'on of the Ministerio de Ciencia e Innovaci\'on MCIN/AEI/10.13039/501100011033 and the ERDF “A way of making Europe” through projects PID2021-125627OB-C32 and PID2024-158486OB-C32. This work is supported by the ERC grant (ERC Advanced Grant SPEAR, GA101200674). Funded by the European Union. Views and opinions expressed are however those of the author(s) only and do not necessarily reflect those of the European Union or the  European Research Council Executive Agency (ERCEA). Neither the European Union nor the granting authority can be held responsible for them.

This work makes use of observations from the LCOGT network. Part of the LCOGT telescope time was granted by NOIRLab through the Mid-Scale Innovations Program (MSIP). MSIP is funded by NSF.

This paper is based on observations made with the Las Cumbres Observatory’s education network telescopes that were upgraded through generous support from the Gordon and Betty Moore Foundation.

Funding for the TESS mission is provided by NASA's Science Mission Directorate. KAC acknowledges support from the TESS mission via subaward s3449 from MIT and NASA grants 80NSSC24K1889 and 80NSSC26K0081.

This is paper is based on observations made with the MuSCAT3 instrument, developed by the Astrobiology Center and under financial supports by JSPS KAKENHI (JP18H05439) and JST PRESTO (JPMJPR1775), at Faulkes Telescope North on Maui, HI, operated by the Las Cumbres Observatory.

This research has made use of the NASA Exoplanet Archive, which is operated by the California Institute of Technology, under contract with the National Aeronautics and Space Administration under the Exoplanet Exploration Program.

This paper contains data taken with the NEID instrument, which was funded by the NASA-NSF Exoplanet Observational Research (NN-EXPLORE) partnership and built by Pennsylvania State University. NEID is installed on the WIYN telescope, which is operated by the National Optical Astronomy Observatory, and the NEID archive is operated by the NASA Exoplanet Science Institute at the California Institute of Technology. NN-EXPLORE is managed by the Jet Propulsion Laboratory, California Institute of Technology under contract with the National Aeronautics and Space Administration.

Funding for KB was provided by the European Union (ERC AdG SUBSTELLAR, GA 101054354). KKM acknowledges support from the New York Community Trust Fund for Astrophysical Research.

TRAPPIST is funded by the Belgian Fund for Scientific Research (Fond National de la Recherche Scientifique, FNRS) under the grant PDR T.0120.21. TRAPPIST-North is a project funded by the University of Liege (Belgium), in collaboration with Cadi Ayyad University of Marrakech (Morocco). 
M.G. and E.J. are FNRS-F.R.S. Research Directors.

Based in part on observations obtained at the Southern Astrophysical Research (SOAR) telescope, which is a joint project of the Minist\'{e}rio da Ci\^{e}ncia, Tecnologia e Inova\c{c}\~{o}es (MCTI/LNA) do Brasil, the US National Science Foundation’s NOIRLab, the University of North Carolina at Chapel Hill (UNC), and Michigan State University (MSU).

Author F.J.P. acknowledges financial support from the Severo Ochoa grant CEX2021-001131-S funded by MCIN/AEI/10.13039/501100011033, and from the Ministerio de Ciencia e Innovación through project PID2022-137241NB-C43.

F. M. acknowledges the financial support from the Agencia Estatal de Investigaci\'{o}n del Ministerio de Ciencia, Innovaci\'{o}n y Universidades (MCIU/AEI) through grant PID2023-152906NA-I00.

P.A.R. and R.T.C acknowledge support from the National Science Foundation under grant No. 1952545.

H.P. acknowledges support by the Spanish Ministry of Science and Innovation with the Ram\'on y Cajal fellowship number RYC2021-031798-I.

\facilities{TESS, Gaia, SOAR (HRCam), Gemini (`Alopeke and Zorro), LCOGT, Palomar (WIRC and PHARO), TRAPPIST, Whitin, Grand-Pra, CMO, ULMT, Teide, FLWO (KeplerCam and TRES), SAI, WIYN (NESSI and NEID), Keck I (HIRES).}

\section*{Data Availability}

The stellar samples and associated data used in this study are available on Zenodo at
\dataset[doi:10.5281/zenodo.21142202]{https://doi.org/10.5281/zenodo.21142202}

\bibliography{master}{}
\bibliographystyle{aasjournal}

\end{document}

%% file: authors.tex
\author[0000-0002-0672-9658]{Jonathan Gomez Barrientos}
\affiliation{Division of Geological and Planetary Sciences, California Institute of Technology, Pasadena, CA 91125, USA}

\author[0000-0002-8965-3969]{Steven Giacalone}
\affiliation{Department of Astronomy, California Institute of Technology, Pasadena, CA 91125, USA}

\author[0000-0002-5375-4725]{Heather A. Knutson}
\affiliation{Division of Geological and Planetary Sciences, California Institute of Technology, Pasadena, CA 91125, USA}

\author[0000-0003-2527-1475]{Shreyas Vissapragada}
\affiliation{The Observatories of the Carnegie Institution for Science, 813 Santa Barbara Street, Pasadena, CA 91101, USA}

\author[0000-0001-9518-9691]{Morgan Saidel}
\affiliation{Division of Geological and Planetary Sciences, California Institute of Technology, Pasadena, CA 91125, USA}
\affiliation{The Observatories of the Carnegie Institution for Science, 813 Santa Barbara Street, Pasadena, CA 91101, USA}

\author[0000-0002-8958-0683]{Fei Dai}
\affiliation{Institute for Astronomy, University of Hawai‘i, 2680 Woodlawn Drive, Honolulu, HI 96822, USA}

\author[0000-0001-6588-9574]{Karen A.\ Collins}
\affiliation{Center for Astrophysics ${\rm \mid}$ Harvard {\rm \&} Smithsonian, 60 Garden Street, Cambridge, MA 02138, USA}

\author[0000-0002-5741-3047]{David~R.~Ciardi}
\affiliation{NASA Exoplanet Science Institute-Caltech/IPAC, Pasadena, CA 91125, USA}

\author[0000-0002-6424-3410]{Jerome P. de Leon}
\affiliation{Komaba Institute for Science, The University of Tokyo, 3-8-1 Komaba, Meguro, Tokyo 153-8902, Japan}

\author[0000-0002-2532-2853]{Steve~B.~Howell}
\affiliation{NASA Ames Research Center, Moffett Field, CA 94035, USA}

\author[0000-0001-9911-7388]{David W. Latham}
\affiliation{Center for Astrophysics ${\rm \mid}$ Harvard {\rm \&} Smithsonian, 60 Garden Street, Cambridge, MA 02138, USA}

\author{Davide Agnetti}
\affiliation{Societ\`a Astronomica Lunae, Castelnuovo Magra, Italy}

\author[0000-0003-1464-9276]{Khalid Barkaoui}
\affiliation{Instituto de Astrof\'isica de Canarias (IAC), Calle V\'ia L\'actea s/n, 38200, La Laguna, Tenerife, Spain}
\affiliation{Astrobiology Research Unit, Universit\'e de Li\`ege, All\'ee du 6 Ao\^ut 19C, B-4000 Li\`ege, Belgium}
\affiliation{Department of Earth, Atmospheric and Planetary Science, Massachusetts Institute of Technology, 77 Massachusetts Avenue, Cambridge, MA 02139, USA}

\author[0000-0001-6637-5401]{Allyson Bieryla}
\affiliation{Center for Astrophysics ${\rm \mid}$ Harvard {\rm \&} Smithsonian, 60 Garden Street, Cambridge, MA 02138, USA}

\author[0000-0001-7124-4094]{C\'{e}sar Brice\~{n}o}
\affiliation{SOAR Telescope/NSF NOIRLab, Casilla 603, La Serena, Chile}

\author[0009-0002-0733-572X]{Polina A. Budnikova}
\affiliation{Sternberg Astronomical Institute, M.V. Lomonosov Moscow State University, 13, Universitetskij pr., 119234, Moscow, Russia}

\author[0009-0003-4203-9667]{Dmitry V. Cheryasov}
\affiliation{Sternberg Astronomical Institute, M.V. Lomonosov Moscow State University, 13, Universitetskij pr., 119234, Moscow, Russia}

\author[0000-0002-2361-5812]{Catherine A.~Clark}
\affiliation{NASA Exoplanet Science Institute-Caltech/IPAC, Pasadena, CA 91125, USA}

\author[0000-0003-2239-0567]{Dennis M.\ Conti}
\affiliation{American Association of Variable Star Observers (AAVSO), 1770 Massachusetts Avenue, STE 121, Cambridge, MA 02140 United States}

\author[0000-0002-5525-7941]{Rain T. Czine}
\affiliation{Department of Physics, Lehigh University, 16 Memorial Drive East, Bethlehem, PA 18015, USA}

\author[0000-0002-0885-7215]{Mark E. Everett}
\affiliation{NSF NOIRLab, 950 N. Cherry Ave., Tucson, AZ 85719, USA}

\author[0000-0003-2192-5371]{Julian C.~van Eyken}
\affiliation{NASA Exoplanet Science Institute-Caltech/IPAC, Pasadena, CA 91125, USA}

\author[0000-0002-4909-5763]{Akihiko Fukui}
\affiliation{Komaba Institute for Science, The University of Tokyo, 3-8-1 Komaba, Meguro, Tokyo 153-8902, Japan}
\affiliation{Instituto de Astrof\'isica de Canarias (IAC), Calle V\'ia L\'actea s/n, 38200, La Laguna, Tenerife, Spain}

\author{Mourad Ghachoui}
\affiliation{Oukaimeden Observatory, High Energy Physics and Astrophysics Laboratory, Cadi Ayyad University, Marrakech, Morocco}
\affiliation{Astrobiology Research Unit, Universit\'e de Li\`ege, All\'ee du 6 Ao\^ut 19C, B-4000 Li\`ege, Belgium}

\author[0000-0003-1462-7739]{Micha\"el Gillon}
\affiliation{Astrobiology Research Unit, Universit\'e de Li\`ege, All\'ee du 6 Ao\^ut 19C, B-4000 Li\`ege, Belgium}

\author[0000-0002-5443-3640]{Eric Girardin}
\affiliation{Grand-Pra Observatory, 1984 Les Haud\`eres, Switzerland}

\author[0000-0001-9927-7269]{Ferran Grau}
\affiliation{Observatori de Ca l'Ou, Sant Mart\'i Sesgueioles, GEECAT, Barcelona, Spain}

\author{Mart\'i Grau}
\affiliation{Observatori de Ca l'Ou, Sant Mart\'i Sesgueioles, GEECAT, Barcelona, Spain}

\author[0000-0002-3985-8528]{Jesus Higuera}
\affiliation{NSF NOIRLab, 950 N. Cherry Ave., Tucson, AZ 85719, USA}

\author[0000-0003-1728-0304]{Keith Horne}
\affiliation{SUPA Physics and Astronomy, University of St. Andrews, Fife, KY16 9SS Scotland, UK}

\author[0000-0002-5978-057X]{Kai Ikuta}
\affiliation{Graduate School of Social Data Science, Hitotsubashi University, 2-1 Naka, Kunitachi, Tokyo 186-8601, Japan}

\author[0000-0002-6480-3799]{Keisuke Isogai}
\affiliation{Okayama Observatory, Kyoto University, 3037-5 Honjo, Kamogatacho, Asakuchi, Okayama 719-0232, Japan}
\affiliation{Department of Multi-Disciplinary Sciences, Graduate School of Arts and Sciences, The University of Tokyo, 3-8-1 Komaba, Meguro, Tokyo 153-8902, Japan}

\author[0000-0001-8923-488X]{Emmanuel Jehin}
\affiliation{Space Sciences, Technologies and Astrophysics Research (STAR) Institute, Universit\'e de Li\`ege, All\'ee du 6 Ao\^ut 19C, B-4000 Li\`ege, Belgium}

\author[0000-0003-0497-2651]{John F. Kielkopf}
\affiliation{Department of Physics and Astronomy, University of Louisville, Louisville, KY 40292, USA}

\author[0000-0002-4197-7374]{Gaia Lacedelli}
\affiliation{Instituto de Astrof\'isica de Canarias (IAC), Calle V\'ia L\'actea s/n, 38200, La Laguna, Tenerife, Spain}
\affiliation{Departamento de Astrof\'isica, Universidad de La Laguna (ULL), E-38206 La Laguna, Tenerife, Spain}

\author[0000-0001-7746-5795]{Colin Littlefield}
\affiliation{Bay Area Environmental Research Institute, Moffett Field, CA 94035, USA}
\affiliation{NASA Ames Research Center, Moffett Field, CA 94035, USA}

\author[0000-0003-2527-1598]{Michael B.~Lund} 
\affiliation{NASA Exoplanet Science Institute-Caltech/IPAC, Pasadena, CA 91125, USA}

\author[0000-0003-3654-1602]{Andrew W. Mann}
\affiliation{Department of Physics and Astronomy, The University of North Carolina at Chapel Hill, Chapel Hill, NC 27599-3255, USA}

\author[0000-0001-9504-1486]{Kim K. McLeod}
\affiliation{Department of Physics and Astronomy, Wellesley College, Wellesley, MA 02481, USA}

\author[0000-0002-7618-8308]{Marco Montalto}
\affiliation{INAF – Osservatorio Astrofisico di Catania, Via S. Sofia 78, 95123, Catania, Italy}

\author[0000-0001-9087-1245]{Felipe Murgas}
\affiliation{Instituto de Astrof\'isica de Canarias (IAC), Calle V\'ia L\'actea s/n, 38200, La Laguna, Tenerife, Spain}
\affiliation{Departamento de Astrof\'isica, Universidad de La Laguna (ULL), E-38206 La Laguna, Tenerife, Spain}

\author[0000-0001-8511-2981]{Norio Narita}
\affiliation{Komaba Institute for Science, The University of Tokyo, 3-8-1 Komaba, Meguro, Tokyo 153-8902, Japan}
\affiliation{Astrobiology Center, 2-21-1 Osawa, Mitaka, Tokyo 181-8588, Japan}
\affiliation{Instituto de Astrof\'isica de Canarias (IAC), Calle V\'ia L\'actea s/n, 38200, La Laguna, Tenerife, Spain}

\author[0000-0003-0987-1593]{Enric Palle}
\affiliation{Instituto de Astrof\'isica de Canarias (IAC), Calle V\'ia L\'actea s/n, 38200, La Laguna, Tenerife, Spain}
\affiliation{Departamento de Astrof\'isica, Universidad de La Laguna (ULL), E-38206 La Laguna, Tenerife, Spain}

\author[0000-0001-5519-1391]{Hannu Parviainen}
\affiliation{Departamento de Astrof\'isica, Universidad de La Laguna (ULL), E-38206 La Laguna, Tenerife, Spain}
\affiliation{Instituto de Astrof\'isica de Canarias (IAC), Calle V\'ia L\'actea s/n, 38200, La Laguna, Tenerife, Spain}

\author[0009-0008-3941-2594]{Treya M. Pember}
\affiliation{Department of Astronomy, Wellesley College, Wellesley, MA 02481, USA}

\author[0000-0003-1572-7707]{Francisco  J. Pozuelos}
\affiliation{Instituto de Astrof\'isica de Andaluc\'ia (IAA-CSIC), Glorieta de la Astronom\'ia s/n, 18008 Granada, Spain}

\author[0000-0002-5005-1215]{Phillip A. Reed}
\affiliation{Department of Physical Sciences, Kutztown University, Kutztown, PA 19530, USA}

\author[0000-0001-8227-1020]{Richard P. Schwarz}
\affiliation{Center for Astrophysics ${\rm \mid}$ Harvard {\rm \&} Smithsonian, 60 Garden Street, Cambridge, MA 02138, USA}

\author[0000-0003-3904-6754]{Ramotholo Sefako}
\affiliation{South African Astronomical Observatory, P.O. Box 9, Observatory, Cape Town 7935, South Africa}

\author[0000-0002-1836-3120]{Avi Shporer}
\affiliation{Department of Physics and Kavli Institute for Astrophysics and Space Research, Massachusetts Institute of Technology, Cambridge, MA 02139, USA}

\author[0000-0001-9263-6775]{Alton Spencer}
\affiliation{Western Connecticut State University, Danbury, CT, 06810}

\author{Gregor Srdoc}
\affiliation{Kotizarovci Observatory, Sarsoni 90, 51216 Viskovo, Croatia}

\author[0000-0003-2163-1437]{Chris Stockdale}
\affiliation{Hazelwood Observatory, Australia}

\author{Mathilde Timmermans}
\affiliation{School of Physics \& Astronomy, University of Birmingham, Edgbaston, Birmingham B15 2TT, United Kingdom}
\affiliation{Astrobiology Research Unit, Universit\'e de Li\`ege, All\'ee du 6 Ao\^ut 19C, B-4000 Li\`ege, Belgium}

\author[0000-0003-3092-4418]{Gavin Wang}
\affiliation{Department of Physics \& Astronomy, Johns Hopkins University, 3400 N. Charles Street, Baltimore, MD 21218, USA}

\author[0000-0003-2127-8952]{Francis P. Wilkin}
\affiliation{Department of Physics and Astronomy, Union College, 807 Union St., Schenectady, NY 12308, USA}

\author{Roberto Zambelli}
\affiliation{Societ\`a Astronomica Lunae, Castelnuovo Magra, Italy}

\author[0000-0002-0619-7639]{Carl Ziegler}
\affiliation{Department of Physics, Engineering and Astronomy, Stephen F. Austin State University, 1936 North St, Nacogdoches, TX 75962, USA}